\pdfoutput=1
\documentclass[a4paper,10pt]{article}

\usepackage[
  a4paper,
  textwidth=180mm,
  textheight=252mm,
  top=20mm,
  headsep=8mm,
  footskip=12mm,
  columnsep=8mm
]{geometry}

\usepackage{fancyhdr}
\usepackage{etoolbox}
\usepackage{titlesec}

\usepackage{xcolor}
\definecolor{clrBlue}{rgb}{0,0.45,0.98}
\definecolor{clrOrange}{rgb}{1,0.498,0.055}
\definecolor{clrGreen}{rgb}{0,0.6,0}
\definecolor{clrRed}{rgb}{0.9412,0.2157,0.2275}
\definecolor{clrPurple}{rgb}{0.5,0.26,0.58}
\definecolor{clrBrown}{rgb}{0.549,0.337,0.294}
\definecolor{clrGray}{rgb}{0.5,0.5,0.5}
\definecolor{clrSafe}{rgb}{0.466,0.674,0.188}
\definecolor{clrDanger}{rgb}{0.635,0.078,0.184}
\definecolor{clrWarning}{rgb}{0.929,0.694,0.125}
\definecolor{clrNeutral}{rgb}{0.5,0.5,0.5}

\usepackage[utf8]{inputenc}
\usepackage[T1]{fontenc}
\usepackage{lmodern}

\usepackage{amsmath}
\usepackage{amssymb}
\usepackage{mathtools}
\usepackage{bm}

\usepackage{siunitx}
\usepackage{graphicx}
\usepackage{booktabs}
\usepackage{multirow}
\usepackage[font=footnotesize,labelfont=bf]{caption}
\usepackage{subcaption}
\usepackage{stfloats}

\graphicspath{{figures/}}

\usepackage[numbers,sort&compress]{natbib}

\definecolor{clrNavy}{rgb}{0.1569 0.3059 0.4314}
\definecolor{clrSage}{rgb}{0.3608 0.5412 0.3373}
\definecolor{clrGold}{rgb}{0.7843 0.6431 0.3647}

\usepackage{xurl}
\usepackage{hyperref}
\hypersetup{
    colorlinks=true,
    linkcolor=clrNavy,
    citecolor=clrSage,
    urlcolor=clrNavy,
    pdftitle={Towards pellet-based density control in STEP: identification, estimation, and predictive control},
    pdfauthor={L. Ceelen, C.A. Orrico, M. Lennholm, J. Mitchell, C. Olde, E. Tholerus, T.O.S.J. Bosman, D. Eldon, W.P.M.H. Heemels, M. van Berkel},
    pdfsubject={Predictive density profile control with pellet injection in integrated STEP simulations},
    pdfkeywords={density profile, pellet injection, predictive control, identification, STEP, JINTRAC}
}

\usepackage[capitalise,noabbrev]{cleveref}

\usepackage{enumerate}
\usepackage{adjustbox}

\newcommand{\hxe}{\hat x_\mathrm{e}}
\newcommand{\xe}{x_\mathrm{e}}
\newcommand{\ureq}{u}
\newcommand{\dreq}{\delta_{\mathrm{req}}}
\newcommand{\Int}{{\mathrm{int}}}
\newcommand{\REF}{{\mathrm{ref}}}
\newcommand{\Ts}{T_{\mathrm{s}}}

\newcommand{\paramSimulationNRho}{150}

\newcommand{\paramSimulationRhoEdge}{0.825}
\newcommand{\paramSimulationNeLim}{1.2}
\newcommand{\paramSimulationUBar}{14.73}

\newcommand{\paramSensorNFir}{2}
\newcommand{\paramSensorNRef}{2}

\newcommand{\paramSensorSigmaNe}{0.0075}
\newcommand{\paramSensorSigmaInt}{0.02}
\newcommand{\paramSensorSigmaRef}{0.005}
\newcommand{\paramPisMaxPelRate}{30}
\newcommand{\paramRomNX}{4}
\newcommand{\paramRomND}{1}

\newcommand{\paramControllerNS}{30}
\newcommand{\paramControllerNC}{32}

\newcommand{\paramControllerEtaD}{0.01}

\newcommand{\paramSafetyFilterNSf}{32}
\newcommand{\paramSafetyFilterSafetyMargin}{0.015}

\fancypagestyle{plain}{%
  \fancyhf{}%
  \fancyfoot[C]{\small\thepage}%
}

\titleformat{\section}{\normalfont\normalsize\bfseries}{\thesection.}{0.6em}{}
\titleformat{\subsection}{\normalfont\normalsize\itshape}{\thesubsection.}{0.6em}{}
\titleformat{\subsubsection}{\normalfont\normalsize\itshape}{\thesubsubsection.}{0.6em}{}

\AtBeginEnvironment{tabular}{\footnotesize}

\newcommand{\orcid}[1]{\href{https://orcid.org/#1}{\includegraphics[width=8pt]{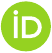}}}
\newcommand{\funding}[1]{\section*{Funding}#1}
\newcommand{\ack}[1]{\section*{Acknowledgments}#1}

\begin{document}

\thispagestyle{plain}

{\noindent\footnotesize\textsf{\color{black!60}PREPRINT}}\\[-4pt]
{\color{black!25}\rule{\textwidth}{0.6pt}}

\vspace{6mm}
\begin{flushleft}
  {\fontsize{17}{21}\selectfont\sffamily\bfseries
    Towards pellet-based density control in STEP: identification, estimation, and predictive control\par}
  \vspace{5mm}
  {\normalsize
    L.~Ceelen$^{1,2,*}$\orcid{0000-0002-6574-1841},
    C.A.~Orrico$^{1,2}$\orcid{0000-0001-8522-0974},
    M.~Lennholm$^{3}$\orcid{0000-0002-3444-3999},
    J.~Mitchell$^{3}$\orcid{0000-0001-6639-4127},
    C.~Olde$^{3}$,
    E.~Tholerus$^{3}$\orcid{0000-0002-3262-1958},
    T.O.S.J.~Bosman$^{1,2}$\orcid{0000-0002-7922-7974},
    D.~Eldon$^{4}$\orcid{0000-0003-1895-0648},
    W.P.M.H.~Heemels$^{1,2}$\orcid{0000-0003-3440-8007},
    M.~van~Berkel$^{1,5}$\orcid{0000-0001-6574-3823}\par}
  \vspace{4mm}
  {\footnotesize
    $^{1}$DIFFER--Dutch Institute for Fundamental Energy Research, Eindhoven, Netherlands\\
    $^{2}$Eindhoven University of Technology, Dept.~of Mechanical Engineering, Control Systems Technology Group, Eindhoven, Netherlands\\
    $^{3}$United Kingdom Atomic Energy Authority, Culham Campus, Abingdon, United Kingdom\\
    $^{4}$General Atomics, San Diego, United States of America\\
    $^{5}$Eindhoven University of Technology, Dept.~of Electrical Engineering, Control Systems Group, Eindhoven, Netherlands\\[4pt]
    $^{*}$Author to whom any correspondence should be addressed. \textbf{E-mail:} \href{mailto:l.ceelen@differ.nl}{l.ceelen@differ.nl}\\[4pt]
    \textbf{Keywords:} density profile, pellet injection, predictive control, identification, STEP, JINTRAC\par}
\end{flushleft}

\vspace{3mm}
{\noindent\color{black!25}\rule{\textwidth}{0.5pt}}
\vspace{2mm}

\noindent{\normalsize\bfseries Abstract}\\[4pt]
Reliable control of the electron density profile in STEP requires pellet injection to sustain burning plasma conditions while respecting actuator and plasma constraints.
As STEP is under development, its control systems are designed and validated in simulation.
We use JINTRAC with the HPI2 model for pellet ablation and deposition as a high-fidelity simulator of STEP-relevant plasma dynamics, and aim for a systematic approach that transfers from simulation to STEP and other devices.
We identify control-oriented models from JINTRAC using pellet-rate multisine perturbations and noisy electron-density profiles.
The identified models reveal a time-scale separation: slow, global responses to the pellet rate that contrast with rapid, localised disturbances from individual pellets.
Using this time-scale separation, a hierarchical predictive control architecture combines long-horizon pellet-rate predictive control with a predictive safety filter that screens individual pellet requests against potential edge-density limit violations.
Instead of aiming for the natural mixed-integer programming formulation, we propose a standard quadratic programme to enable longer prediction horizons and improve real-time tractability.
Both the controller and the safety filter rely on the full density profile, which a state observer reconstructs online from noisy interferometer and reflectometer measurements.
Closed-loop simulations demonstrate tracking of core-density targets while enforcing edge-density limits with reactor-relevant diagnostics.

\vspace{2mm}
{\noindent\color{black!25}\rule{\textwidth}{0.5pt}}

\clearpage
\section*{Symbols and notation}

\begingroup
\footnotesize
\setlength{\tabcolsep}{2pt}
\renewcommand{\arraystretch}{1.08}

\noindent
\begin{minipage}[t]{0.485\textwidth}
\begin{tabular}{@{}>{\raggedright\arraybackslash}p{0.27\linewidth}>{\raggedright\arraybackslash}p{0.64\linewidth}@{}}
\toprule
Symbol & Meaning \\
\midrule
\multicolumn{2}{@{}l}{\textit{Plasma, time grid, and diagnostics}} \\
$k$, $t^k$ & Fine-grid sample index and time. \\
$\Ts$ & Fine-grid sampling time. \\
$\rho$ & Normalized flux coordinate. \\
$n_\rho$ & Number of radial grid points. \\
$n_e^k$, $n_e(\rho,t^k)$ & Electron density profile, in $10^{20}\,\mathrm{m}^{-3}$. \\
$\hat n_e^{k|k}$ & Density-profile estimate at time $k$ after using measurements through $k$. \\
$n_e^{\mathrm{lim}}$ & Prescribed edge-density limit. \\
$\rho_{\mathrm{edge}}$ & Location for the edge-density constraint. \\
$y^k$ & Stacked diagnostic measurement vector. \\
$y_{n_e}^k$ &  Density profile measurement. \\
$y_{\Int}^k$ & Interferometer measurement. \\
$y_{\REF}^k$ & Reflectometer measurement. \\
$C_{\Int}$, $C_{\REF}$ & Interferometer, and reflectometer output matrices. \\
$p_{\Int}$, $p_{\REF}$, $p$ & Number of interferometer, reflectometer, and total diagnostic channels. \\
$\ell_j$ & Geometry of interferometer chord $j$. \\
$\rho_{\REF}^j$ & Flux location of reflectometer channel $j$. \\
$v^k$, $w^k$ & Measurement and process-noise terms. \\
$\sigma_{n_e}$, $\sigma_{\Int}$, $\sigma_{\REF}$ & Standard deviations used for profile, interferometer, and reflectometer noise. \\
\addlinespace[1mm]
\multicolumn{2}{@{}l}{\textit{Actuation and timing}} \\
$\ureq^k$, $\bar\ureq$ & Requested and nominal pellet rate. \\
$\ureq_{\max}$ & Maximum pellet request rate. \\
$\dreq^k$ & Binary pellet request from the quantiser. \\
$\delta^k$ & Accepted/applied binary pellet injection. \\
$\tilde\ureq^k$ & Pellet-rate deviation $\ureq^k-\bar\ureq$. \\
$\tilde\delta^k$ & Pellet-count deviation $\delta^k-\bar\ureq\Ts$. \\
$x_q^k$ & Integrated pellet state. \\
$T_{\mathrm{mpc}}$ & MPC update period. \\
$N_{\mathrm{s}}$ & coarse grid step for MPC, $T_{\mathrm{mpc}}=N_{\mathrm{s}}\Ts$. \\
$N_{\mathrm{c}}$ & MPC prediction horizon (coarse steps). \\
$N_{\mathrm{sf}}$ & Safety-filter horizon. \\
\bottomrule
\end{tabular}
\end{minipage}\hfill
\begin{minipage}[t]{0.485\textwidth}
\begin{tabular}{@{}>{\raggedright\arraybackslash}p{0.27\linewidth}>{\raggedright\arraybackslash}p{0.64\linewidth}@{}}
\toprule
Symbol & Meaning \\
\midrule
\multicolumn{2}{@{}l}{\textit{Frequency-domain identification and models}} \\
$m$ & Discrete Fourier transform bin index. \\
$m_i$ & Excited multisine harmonic index. \\
$M$ & Number of excited harmonics. \\
$f_0$ & Fundamental multisine frequency. \\
$f_i=f_{m_i}$ & Excited frequency associated with harmonic $m_i$. \\
$\hat z[m]$ & DFT coefficient of signal $z^k$ at bin $m$. \\
$\Phi_x$ & Reduced density-perturbation basis. \\
$x^k$, $n_x$ & Reduced perturbation state and model order. \\
$A_x$, $B_x$, $C_x$ & Identified pellet-rate perturbation model. \\
$B_\delta$ & Discrete-pellet input matrix. \\
$\Phi_d$ & Disturbance basis. \\
$d^k$, $n_d$ & Disturbance state and disturbance-model order. \\
$C_d$, $\bar d$ & Disturbance output map and nominal disturbance coefficient. \\
\addlinespace[1mm]
\multicolumn{2}{@{}l}{\textit{Observer and control}} \\
$\xe^k$ & Extended observer state containing $x^k$, $d^k$. \\
$\hxe^{k|k}$ & Extended-state estimate at time $k$ after using measurements through $k$. \\
$A_{\mathrm{e}}$, $B_{\mathrm{e}}$, $C_{\mathrm{e}}$ & Extended observer model matrices. \\
$K_\infty$ & Steady-state Kalman gain. \\
$P_\infty$ & Steady-state predicted error covariance. \\
$Q$, $R$ & Process and measurement-noise covariance matrices. \\
$r^k$ & Interferometer density reference. \\
$x_a$, $u_a$, $r_a$ & Artificial steady state, input, and reference. \\
$\tilde u^i$ & Centered MPC pellet rate on coarse grid. \\
$A_{\mathrm{c}}$, $B_{\mathrm{c}}$ & Coarse-grid lifted model matrices. \\
$e_{\Int^1}$, $e_{\mathrm{edge}}$ & Selectors for the core interferometer and edge-density constraint. \\
$a_x^\top$, $a_d^\top$ & Constraint rows mapping state and disturbance to edge density. \\
$\mathcal{U}$, $\mathcal{D}$ & Centered input set and disturbance-estimate bound. \\
$\bar{\mathcal{X}}_{\mathrm{e}}$ & Tightened edge-density state set. \\
$Q_{\mathrm{c}}$, $R_{\mathrm{c}}$, $S_{\mathrm{c}}$ & MPC tracking, input, and steady-state weights. \\
$P_{\mathrm{c}}$, $K_{\mathrm{c}}$ & Terminal weight and feedback gain. \\
$\mathcal{Z}_f$ & Terminal set. \\
$\epsilon_{\mathrm{sf}}$, $\delta_{\mathrm{safe}}^k$ & Safety-filter density margin and pellet-acceptance indicator. \\
\bottomrule
\end{tabular}
\end{minipage}

\endgroup

\clearpage
\twocolumn

\section{Introduction}
\label{sec:introduction}

The UK's main fusion energy project, the Spherical Tokamak for Energy Production (STEP), will deploy a prototype power plant in the 2040s~\cite{Baker2024}.
Unlike traditional tokamaks, STEP's spherical geometry enables higher normalised pressure, greater plasma elongation, and a larger bootstrap current fraction, making the plant more compact and economically attractive~\cite{Peng1985, Waldon2024, Meyer2024, Lux2024}.
For reliable and efficient operation, control systems suppress disturbances, mitigate disruptions, and manage off-normal events across ramp-up, flat-top, and ramp-down phases~\cite{Lennholm2024a, Lennholm2024b, Kool2026}.

This work focuses on the plasma density control system, which regulates the electron density profile using pellet injection during the flat-top phase.
The core density must remain sufficiently high to sustain a high-power burning plasma.
Pellet fuelling also maintains an approximately 1:1 D:T fuel ratio~\cite{Lennholm2025} and, in STEP, contributes to radiated power control through impurity-doped pellets~\cite{Lord2024}.
The density profile and its gradients are also important for STEP's largely non-inductive operation~\cite{Waldon2024}, as the bootstrap current~\cite{Peeters2000}, and the electron-cyclotron and electron-Bernstein-wave current drive~\cite{Biswas2025} depend on the profile, while the edge-density gradients additionally affect impurity transport~\cite{Angioni2014}.
If the edge density exceeds the H-mode density limit~\cite{Giacomin2022}, an H--L back-transition or disruption can occur.
The density profile must therefore stay within an operating space~\cite{Lennholm2024a, Lennholm2024b, Kool2026}, making density control crucial to machine performance and protection.

These requirements motivate model predictive control (MPC), which repeatedly solves a finite-horizon optimisation problem using a prediction model and explicit constraints.
Bosman \textit{et al.}~\cite{Bosman2022} introduced constrained pellet-rate MPC for density-profile control, and subsequent JINTRAC simulations showed predictive density-profile control with pellet-rate actuation~\cite{Bosman2023}.
The same studies highlighted a limitation of this approximation, as reactor-relevant pellet sizes make fuelling discrete, so individual pellets can cause constraint violations if the controller only optimises a pellet rate.
Orrico \textit{et al.}~\cite{Orrico2023} therefore formalised discrete-pellet density control as a mixed-integer MPC (MI-MPC) problem, in which the binary decision to fire a pellet at each step is an optimisation variable.
Because mixed-integer optimisation can be expensive for real-time control~\cite{Kirches2011}, they proposed a penalty-term homotopy MPC (PTH-MPC) algorithm that relaxes the binary constraints on the pellet-firing variables and uses increasing penalties to drive the solution towards $\{0,1\}$ through repeated quadratic programmes (QPs).
In \cite{Orrico2025}, this algorithm successfully controlled the density profile in JINTRAC simulations of an ITER scenario.
This established the importance of pellet discreteness.
Although PTH-MPC avoids solving a mixed-integer problem, it still optimises a pellet-by-pellet firing sequence over the prediction horizon and requires repeated QPs at each control update.

Moving predictive density control with pellets towards practice requires addressing two further challenges.
The first is obtaining a validated prediction model of the density dynamics.
Previous pellet-MPC studies used drift-diffusion prediction models tuned to the considered scenario~\cite{Bosman2023,Orrico2025}, but their predictive accuracy was not validated.
In contrast, this work identifies control-oriented models directly from input--output data, using JINTRAC~\cite{Romanelli2014} with the HPI2 pellet ablation and deposition model~\cite{Koechl2012} as a high-fidelity representation of STEP's density dynamics.
These data are gathered from multisine perturbation experiments~\cite{Pintelon2012}.
Because the same identification procedure can be carried out experimentally, as demonstrated on contemporary devices in~\cite{vanBerkel2026}, it also offers a route to validate the high-fidelity simulator against measured plasma dynamics~\cite{Derks2026}.

The second is estimating the density profile from the available diagnostics.
The control objectives and constraints are defined on the density profile, namely a core-density target and an edge-density limit, yet reactor constraints limit real-time profile information to diagnostics such as interferometry and reflectometry~\cite{Lennholm2024b, Biel2015}.
Interferometry provides only line-integrated density, and reflectometry measures the profile in the edge.
A model-based observer is therefore used to reconstruct the full profile from these measurements~\cite{Blanken2018}, which in turn relies on the same control-oriented model.
By fusing several diagnostics, an observer can also provide redundancy, so that the estimate does not depend on a single sensor remaining available during operation.

This work addresses these modelling, estimation, and control challenges with three main contributions, demonstrated in simulations of a flat-top STEP discharge in JINTRAC.
First, we present a systematic identification method with pellets for control-oriented models.
The identification method developed here uses a frequency-domain least-squares regression analogous to the time-domain dynamic mode decomposition with control (DMDc) \cite{Proctor2016}.
This experiment reveals a time-scale separation, where the bulk density responds slowly to changes in pellet rate, whereas individual pellets cause rapid, localised disturbances near the deposition region.
By using this structure, the method yields three models from a single experiment: a pellet-rate model for long-horizon prediction, a discrete-pellet model for pellet-injection constraint checks, and a disturbance model for offset-free control.

Second, like PTH-MPC, the proposed design explicitly accounts for pellet discreteness and density constraints; unlike PTH-MPC, it separates long-horizon density regulation from pellet injection decisions.
A pellet-rate MPC with artificial references~\cite{Krupa2024} optimises core density targets over long horizons while maintaining recursive feasibility.
When the requested density cannot be reached, the artifical reference controller tracks the closest feasible reference.
A quantiser converts the optimised pellet rate into binary pellet requests, which a predictive safety filter\footnote{Here, safety refers to machine protection, not personnel safety.} screens against the edge-density limit before injection.
Thus, the MPC optimises a continuous pellet rate, while the quantiser and safety filter handle individual pellet requests.
The long-horizon MPC therefore remains a single convex QP, enabling longer prediction horizons without mixed-integer or homotopy iterations.

Our third contribution closes the loop under reactor-relevant diagnostic constraints and measurement noise.
Rather than assuming full profile access~\cite{Bosman2023,Orrico2025}, we reconstruct the density profile from a limited number of noisy interferometer and reflectometer signals, and the predictive controller enforces the core-density target and density limits on this reconstructed profile.
The simulations show that accurate density tracking and constraint satisfaction remain achievable once the idealised assumptions of full profile access and exact models are removed.

The paper is organised as follows.
\cref{sec:system} formulates the control problem by specifying the control objective, the plant and pellet actuator, and the available diagnostics.
\cref{sec:architecture} presents the proposed control architecture.
\cref{sec:identification} details the identification experiments in JINTRAC and the resulting models.
\cref{sec:observer} constructs the observer, and \cref{sec:control} develops the hierarchical control design.
\cref{sec:results} assesses the closed-loop control performance.
Finally, \cref{sec:discussion} discusses limitations and future directions.

\section{Problem statement}
\label{sec:system}

\begin{figure}[!b]
    \centering
    \includegraphics[width=0.85\columnwidth]{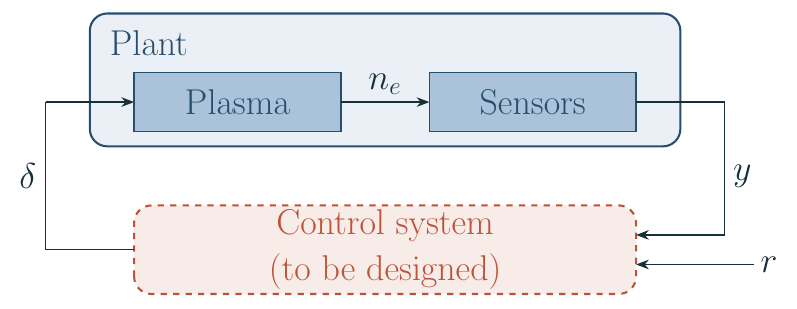}
    \caption{
        Density control problem.
        Discrete pellet injections $\delta$ drive the plasma, producing the density profile $n_e$, which the sensors observe as a noisy measurement $y$.
        The control system to be designed must compute $\delta$ from $y$ and the reference $r$ so that the core density tracks $r$ while the edge density stays within its limit.
    }
    \label{fig:problem_setup}
\end{figure}

\Cref{fig:problem_setup} summarises the density control problem considered in this work.
Discrete pellet injections $\delta$ drive the plasma, whose electron density profile $n_e$ is observed only through a limited set of noisy diagnostics $y$.
The task is to design a control system that, from these diagnostics and a reference $r$, computes the pellet injections so that the core density tracks $r$ while the edge density respects an operational limit.
This section specifies the elements of the problem: the control objective, the plant and pellet actuator, and the diagnostic sensors.
The control system itself is developed in the remainder of the paper, starting from the architecture in \cref{sec:architecture}.

\subsection{Control objective}
The control objective is to regulate the electron density profile $n_e(\rho,t)$ [$10^{20}$\,m$^{-3}$] by pellet injection while tracking a scalar reference $r(t)$ [$10^{20}$\,m$^{-2}$], representing the desired line-integrated density measured by an interferometer rather than a full profile reference.
This choice is motivated by two factors: for a single actuator, each steady-state input determines the density profile, making a scalar target sufficient; and line-integrated density is directly measured by interferometry, avoiding reliance on profile reconstruction for tracking.
Here $\rho \in [0,1]$ is the normalised flux coordinate, from the magnetic axis ($\rho=0$) to the separatrix ($\rho=1$), and time $t \in \mathbb{R}_{\geq 0}$ [s].

The edge-density constraint is $n_e^{\mathrm{edge}}(t) \leq n_e^{\mathrm{lim}}$, where $n_e^{\mathrm{edge}}(t)$ denotes the density near the edge, \textit{i.e.}, $n_e^{\mathrm{edge}}(t)=n_e(\rho_{\mathrm{edge}},t)$, and $n_e^{\mathrm{lim}}$ is the operational limit.
In this work, we assume $\rho_{\mathrm{edge}} = \paramSimulationRhoEdge$, located in the outer region where H-mode density limits are most relevant.
As a restrictive constraint for the density limit, we set $n_e^{\mathrm{lim}} = \paramSimulationNeLim\times 10^{20}$\,m$^{-3}$.
This value is chosen for demonstration purposes and is not intended to represent the actual STEP density limit.

The controller must track the reference and enforce the edge-density constraint using noisy interferometer and reflectometer measurements.
For control and simulation, we use a discrete-time grid with sampling period $\Ts= 1\,\mathrm{ms}$, and sampled times $t^k = k\Ts$ for $k \in \{0,1,\ldots\}$.

\subsection{Plant: STEP tokamak in JINTRAC}
\label{sec:process}
The plant in \cref{fig:problem_setup} represents the plasma dynamics and is simulated using the JINTRAC integrated modelling framework~\cite{Romanelli2014}.
JINTRAC couples core, pedestal, and boundary physics models, can evaluate reactor designs~\cite{Tholerus2024}, and is used here with the HPI2 pellet ablation and deposition model~\cite{Koechl2012} to produce time-dependent predictive simulations of the flat-top phase of a STEP discharge.
The scenario and model settings are fixed throughout the simulations.
In the closed-loop simulations of \cref{sec:results}, the controller is coupled to JINTRAC through MUSCLE3~\cite{Veen2020}.
The plant takes the discrete-pellet command $\delta^k$ as input and produces the electron density profile $n_e(\rho,t^k)$ for $\rho\in[0,1]$ as output.

The plasma represents a flat-top, core plasma state computed with the integrated core transport solver JETTO within JINTRAC, evaluated at a STEP design point with aspect ratio $A=1.8$, major radius $R_0=4.3$\,m, geometric-axis toroidal field $B_0=3.0$\,T, and fusion power $P_\mathrm{fus}\approx1.8$\,GW.
The integrated modelling workflow used to explore the STEP flat-top operating space, of which this design point is one realisation, is described in~\cite{Tholerus2024}.
JETTO is run in an ``assumption-integrator'' mode: core confinement is not predicted but assumed so as to reach the target operating point, with anomalous transport modelled by the Bohm/gyro-Bohm model whose heat diffusivities are scaled to achieve the target $P_\mathrm{fus}$.
Core radiation and impurity transport are not treated self-consistently: a fixed core radiation fraction of $70\%$ with a flat radiated-power-density profile is assumed, and the effective charge is held approximately fixed at $Z_\mathrm{eff}\approx2.8$.
The changes in kinetic-profile gradients following pellet injection may affect neoclassical and hence impurity transport, thus such effects are not modelled.

\begin{figure}[!b]
    \centering
    \includegraphics[width=0.925\columnwidth]{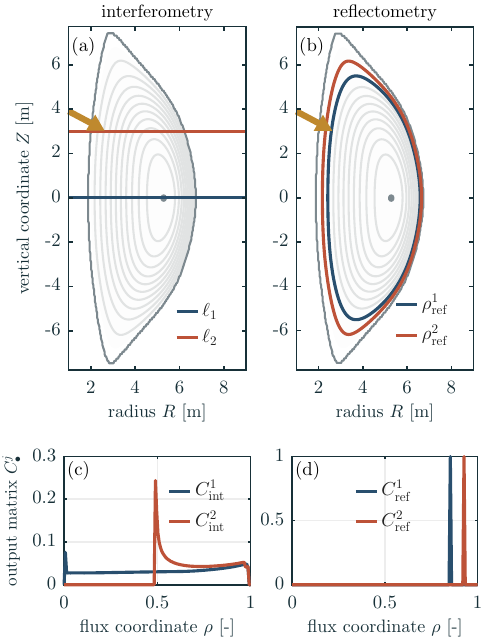}
    \caption{
        Sensor model.
        (a) STEP poloidal flux geometry with the $\paramSensorNFir$ interferometer chords $\ell_j$.
        (b) Reflectometer flux labels $\rho_\REF^j$ shown on the same poloidal geometry.
        (c) Interferometer output matrix rows $C_{\Int}^j$ versus $\rho$.
        (d) Reflectometer output matrix rows $C_{\REF}^j$ versus $\rho$.
        The arrow in (a-b) represents the pellet injection path.
    }
    \label{fig:sensors}
\end{figure}

Pellets are injected along the fixed path indicated by the arrow in \cref{fig:sensors}(a--b).
Each pellet is modelled in HPI2 as a spherical deuterium--tritium pellet with a $50{:}50$ D--T fuel ratio, a diameter of $3.2$\,mm, and an injection velocity of $400$\,m/s.
This diameter matches the volume of a $3$\,mm cylindrical pellet, the reference fuelling-pellet size in the current STEP fuel-cycle design.

Pellet fuelling is discrete, as the injector delivers individual pellets rather than a continuous particle source.
We model the actuator as injecting at most one pellet per sampling period, so the injected signal is binary, $\delta^k\in\{0,1\}$, where $\delta^k=1$ denotes a single pellet at time $t^k$.
Since the STEP pellet injection system is still under development, we bound the achievable injection rate by a maximum pellet rate $\ureq_{\max}=\paramPisMaxPelRate$\,pellet/s, and the model omits time-of-flight delays, pellet losses, and size variations.
The discreteness of $\delta^k$ is a property of the plant that the control system must respect; how a pellet-rate command is converted into this discrete injection is part of the control architecture (\cref{sec:architecture}).

The electron density profile is sampled on a uniform radial grid with $n_\rho=\paramSimulationNRho$ points.
At each time $t^k$ and grid point $\rho_r$, the values $n_e(\rho_r,t^k)$ are stacked into the density vector $n_e^{k}\in\mathbb{R}^{n_\rho}$.
The profile $n_e^{k}$ is not available for real-time feedback in a reactor environment because of diagnostic limitations~\cite{Lennholm2024a,Biel2015}; only the noisy diagnostics defined next are accessible online.

\subsection{Sensor: interferometer \& reflectometer model}
\label{sec:sensor}
The sensors in \cref{fig:problem_setup} map the density profile to reactor-relevant measurement signals.
Interferometry provides line-integrated density; reflectometry infers localised edge density from microwave propagation and reflection.
The synthetic reflectometer used here is therefore a simplified point-measurement representation of an inversion process~\cite{Carrard2025}.
In a reactor, both sensors are limited in number and corrupted by noise.

The interferometer measures integrated electron density along a line of sight $\ell_j$.
We use $p_\Int=\paramSensorNFir$ horizontal chords intersecting the core plasma, as shown in \cref{fig:sensors}(a), representative of the limited diagnostic access expected in a reactor environment.
For simplicity, chords lie in the poloidal plane.
Using the discretised density profile on the $\rho$ grid, the $j$th chord measurement at time $t^k$ is modelled as a weighted sum
\begin{equation}
    y_{\Int,j}^{k} = \sum_{r=1}^{n_\rho} l_r^j\, n_e(\rho_r,t^k) + v_{\Int,j}^{k}
    = C_{\Int}^j n_e^{k} + v_{\Int,j}^{k},
    \label{eq:int_scalar}
\end{equation}
where $C_{\Int}^j \in \mathbb{R}^{1\times n_\rho}$ collects the chord weights $l_r^j$, derived from the poloidal flux map and chord geometry $\ell_j$, and $v_{\Int,j}^{k}\sim\mathcal{N}(0,\sigma_{\Int}^2)$ is Gaussian noise with $\sigma_{\Int}=\paramSensorSigmaInt\times 10^{20}$\,m$^{-2}$, for $j\in\{1,2\}$.
Stacking the chords yields
\begin{equation}
    y_{\Int}^k = C_{\Int} n_e^{k} + v_{\Int}^k ,
    \label{eq:int_stacked}
\end{equation}
where $y_{\Int}^k \in \mathbb{R}^{p_{\Int}}$, $C_{\Int} \in \mathbb{R}^{p_{\Int}\times n_\rho}$, and $v_{\Int}^k \in \mathbb{R}^{p_{\Int}}$.
The rows of $C_{\Int}$ are shown in \cref{fig:sensors}(c).

In the synthetic model, the reflectometer measures the density at $p_\REF = \paramSensorNRef$ predefined flux labels $\rho_\REF^j\in\{0.85,\,0.93\}$ in the edge region, as indicated in \cref{fig:sensors}(b).
Specifically, the reflectometer is modelled as
\begin{equation}
    y_{\REF,j}^{k} = n_e(\rho_\REF^j,t^k) + v_{\REF,j}^{k}
    = C_{\REF}^j n_e^{k} + v_{\REF,j}^{k}.
\end{equation}
Here, $C_{\REF}^j \in \mathbb{R}^{1\times n_\rho}$ denotes the row vector that selects the density at $\rho_\REF^j$ from the discretised profile.
Stacking the reflectometer measurements for $j\in\{1,2\}$ yields
\begin{equation}
    y_\REF^{k} = C_\REF n_e^{k} + v_\REF^k ,
\end{equation}
where $y_\REF^k \in \mathbb{R}^{p_\REF}$, $C_\REF \in \mathbb{R}^{p_\REF\times n_\rho}$, $v_\REF^k \in \mathbb{R}^{p_\REF}$, and $v_\REF^k \sim \mathcal{N}(0,\sigma_\REF^2 I)$ with $\sigma_\REF=\paramSensorSigmaRef\times 10^{20}$\,m$^{-3}$.
The rows of $C_\REF$ are shown in \cref{fig:sensors}(d).
Here the inner reflectometer label $\rho_\REF=0.85$ lies close to the edge-constraint location $\rho_{\mathrm{edge}}=\paramSimulationRhoEdge$, so in this scenario the limit is observed almost directly.
In general, the constraint does not necessarily align with a reflectometer channel, and the observer of \cref{sec:observer} evaluates the limit on the reconstructed profile by fusing measurements.

The combined measurement vector is
\begin{equation}
    y^{k} =
    \left[
    \begin{array}{c}
        y_{\Int}^{k} \\
        y_\REF^{k}
    \end{array}
    \right]
    = C n_e^k + v^k \in \mathbb{R}^{p},
\end{equation}
where $p = p_{\Int} + p_\REF = 4$ is the total number of sensors.
The full output matrix and noise vector are:
\begin{equation}
    C =
    \left[
    \begin{array}{c}
        C_{\Int} \\
    C_\REF
    \end{array}
    \right]
    \in \mathbb{R}^{p\times n_\rho},
    \qquad
    v^k =
    \left[
    \begin{array}{c}
        v_{\Int}^k \\
        v_\REF^k
    \end{array}
    \right].
\end{equation}

\subsection{Offline density profile reconstruction}
\label{sec:profile_reconstruction}
While the density profile $n_e^k$ is not available for real-time feedback, an estimate of it can be reconstructed offline by post-processing diagnostic data together with integrated modelling and equilibrium reconstruction~\cite{Valovic2019,Marin2021,Alvarez2026}.
Such a reconstruction is too slow and data-intensive for real-time use, but it can be available after a dedicated experiment and is used in this work solely for system identification (\cref{sec:identification}).
We mimic this offline reconstruction with the JINTRAC profile and, to represent reconstruction errors, add noise to it,
\begin{equation}
    y_{n_e}^k = n_e^{k} + w_{n_e}^k,
    \label{eq:profile_noise}
\end{equation}
where $w_{n_e}^k \sim \mathcal{N}(0, \sigma_{n_e}^2 I)$ with $\sigma_{n_e} = \paramSensorSigmaNe\times10^{20}$\,m$^{-3}$.
The reconstructed profile $y_{n_e}^k$ is used only offline; the closed-loop controller and observer rely on the reactor-relevant diagnostics $y^k$ defined above.

The JINTRAC plant and sensor model define the fixed input--output behaviour to be controlled; the control system acts on this plant without changing it and is developed in the remainder of the paper.
\section{Control architecture}
\label{sec:architecture}

\begin{figure}[!b]
    \centering
    \includegraphics[width=0.89\columnwidth]{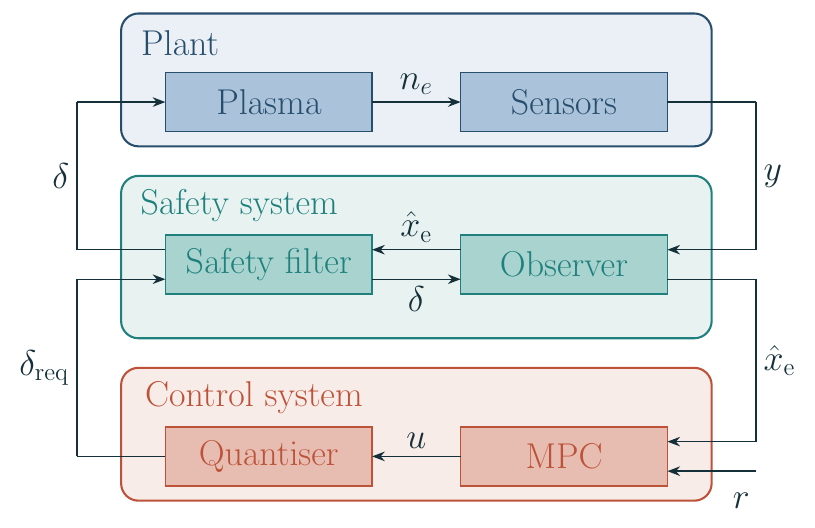}
    \caption{
        Diagram of the control architecture.
        The MPC computes a pellet request rate $\ureq$ from the reference $r$ and observer state $\hxe$.
        The quantiser converts $\ureq$ into discrete requests $\dreq$, which a safety filter screens against the edge-density limit before injection $\delta$.
        JINTRAC produces the density profile $n_e$; the sensors measure a noisy $y$, from which the observer reconstructs $\hat n_e$.
    }
    \label{fig:control_objective}
\end{figure}

This section presents the control system proposed to solve the problem of \cref{sec:system}, summarised in \cref{fig:control_objective}.
It combines a model predictive controller (MPC), a pellet quantiser, a predictive safety filter, and a state observer.
The MPC computes a pellet request rate $\ureq$ from the reference $r$ and the observer estimate $\hxe$.
The quantiser converts this rate into discrete-pellet requests $\dreq$, which the safety filter screens against the edge-density limit before the injection $\delta$ reaches the plant.
The observer reconstructs the density profile from the noisy diagnostics $y$ and feeds both the MPC and the safety filter.

The architecture uses a separation of time scales between the slow, global density response to the pellet rate and the fast, localised effect of individual pellets, identified in \cref{sec:identification}.
The MPC uses the slow dynamics to optimise the pellet rate over a long horizon, while the quantiser and safety filter handle individual pellets on the fast sampling grid.
Keeping the pellet rate as the MPC variable preserves a convex quadratic-programme formulation and avoids a mixed-integer problem, while the safety filter still enforces the edge-density limit of individual pellets.
The observer makes the full density profile available for the edge-density constraint and enables offset-free tracking.

The remainder of the paper develops these components: \cref{sec:identification} identifies the control-oriented models, \cref{sec:observer} designs the observer, and \cref{sec:control} develops the MPC and the safety filter.
The pellet quantiser, used in the identification and the control design, is defined next.

\subsection{Pellet quantiser: from pellet rate to pellet injection}
\label{sec:quantiser}
The pellet request rate $\ureq^k\in[0,\ureq_{\max}]$ is the command produced by the MPC, measured in pellet/s.
The pellet quantiser converts this rate into a sequence of discrete-pellet requests $\dreq^k$.
A pellet request is modelled as a binary signal $\dreq^k\in\{0,1\}$, where $\dreq^k=1$ denotes a request at time $t^k$ and $\dreq^k=0$ denotes no request.
The requested pellets $\dreq^k$ are screened by the predictive safety filter, and the injected pellets are denoted by $\delta^k$.

We compute $\dreq^k$ from $\ureq^k$ via an integrator state $x_q^k$, which quantifies the integrated requested pellet count.
The integrator updates as
\begin{equation}
    x_{\mathrm{q}}^{k+1} = x_{\mathrm{q}}^k + \ureq^k \Ts, \quad \mathrm{with} \quad
    x_{\mathrm{q}}^0 = 0,
    \label{eq:pellet_integrator}
\end{equation}
and a request is triggered when $x_{\mathrm{q}}^k$ crosses an integer,
\begin{equation}
    \dreq^k(x_{\mathrm{q}}^k,u^k) =
    \left\{
    \begin{array}{ll}
        1, & \mathrm{if}\ \lfloor x_{\mathrm{q}}^{k+1} \rfloor > \lfloor x_{\mathrm{q}}^k \rfloor, \\[0.3em]
        0, & \mathrm{otherwise}.
    \end{array}
    \right.
    \label{eq:pellet_injector}
\end{equation}
Here, $\lfloor\cdot\rfloor$ denotes the floor function, which rounds the argument down to the nearest integer.
Since $x_{\mathrm{q}}^k$ accumulates $\ureq \Ts$ per step for a constant command $\ureq$, the time-averaged injection rate of $\dreq$ equals $\ureq$.
With $\ureq_{\max}\Ts < 1$, the quantiser requests at most one pellet per sample.

\section{System identification}
\label{sec:identification}

The observer, MPC, and safety filter in \cref{fig:control_objective} require control-oriented models mapping pellet-fuelling inputs $\ureq^k$ and $\delta^k$ to the density profile $n_e^k$ and diagnostic responses $y^k$.
In JINTRAC, as in a real device, these density dynamics are nonlinear and governed by coupled transport processes whose internal state is high-dimensional and not directly accessible.
We treat JINTRAC as a high-fidelity surrogate for STEP's density dynamics and identify a control-oriented model directly from input--output data.
Around the fixed flat-top operating point, a local linear time-invariant (LTI) approximation can be adequate; we therefore identify a reduced-order LTI model of order $n_x \ll n_\rho$, where $n_\rho=\paramSimulationNRho$ is the number of radial grid points representing the profile.
Because the identification method uses input--output data and not JINTRAC's internal equations, the data could be generated by another simulator or collected from experiments using the same perturbation experiment, allowing validation and comparison studies~\cite{vanBerkel2026,Derks2026,Valovic2019,Marin2021,Alvarez2026}.

We obtain this model from a single JINTRAC experiment using two steps: a low-dimensional spatial basis that captures the dominant pellet-driven profile shapes, analogous to proper orthogonal decomposition (POD)~\cite{Chatterjee2000}; and a frequency-domain least-squares regression that fits the reduced dynamics at the excited frequencies of a multisine perturbation, analogous to dynamic mode decomposition with control (DMDc)~\cite{Proctor2016}.
The experiment perturbs the pellet request rate $\ureq^k$ around the nominal flat-top pellet rate with a multisine, which concentrates input energy at the excited harmonics and thereby improves the signal-to-noise ratio (SNR)~\cite{Pintelon2012}.
These perturbations remain local to the operating point, so the identification yields a linear approximation of the nonlinear dynamics.
If the dynamics change substantially at other operating conditions, the same experiment can be repeated to quantify the nonlinearity and, if necessary, account for it in the controller and observer design, \textit{e.g.}, by using LPV methods~\cite{Morato2020} or robust techniques~\cite{Mayne2016}.

Using this dataset, we identify three linear models:
\begin{enumerate}[i]
    \item \emph{Pellet-rate model} mapping pellet-rate to the density profile and diagnostics, suitable for long-horizon prediction in MPC.
    \item \emph{Discrete-pellet model} mapping the realised pellet sequence to the density profile and diagnostics, suitable for pellet predictions in the safety filter.
    \item \emph{Disturbance model} capturing slowly-varying dynamics affecting the density profile and diagnostics, enabling offset-free MPC~\cite{Maeder2009}.
\end{enumerate}

The diagnostic signals $y^k$ are available online, whereas the density profile $n_e^k$ is not (\cref{sec:process}).
For identification, however, we use the offline reconstructed density profile $y_{n_e}^k$ introduced in \cref{sec:profile_reconstruction}, which mimics an integrated-modelling reconstruction of the JINTRAC profile with added noise $w_{n_e}^k$ to represent reconstruction errors.
This profile is used for identification; the closed-loop controller and observer rely on the reactor-relevant diagnostics $y^k$ of \cref{sec:sensor}.

\subsection{Multisine pellet-rate perturbation}\label{sec:multisine_perturbation}
To generate informative data for system identification, we perturb the pellet rate with a multisine signal.
The multisine has a period of $N$ samples.
We use the discrete Fourier transform (DFT) to isolate the periodic response at the perturbed multisine harmonics, where the perturbation energy is concentrated and the SNR is highest; the DFT convention and local polynomial method (LPM)~\cite{Pintelon2012} used to estimate the harmonics are given in \cref{app:frequency_domain_identification}.
The LPM compensates for the residual transient effects~\cite{vanBerkel2020}.
Here, excitation means perturbing the pellet-rate command to reveal the plasma response, and the perturbed frequencies are integer multiples of the fundamental frequency $f_0$\,[Hz] of the multisine.

We use $m$ for the DFT-bin index and $f_m=m f_0$ for the corresponding frequency.
The multisine excites a chosen set of harmonic indices $m_i\in\mathbb{N}$, $i=1,\ldots,M$, defined by the DFT coefficients $\hat \ureq[m_i]$, with $\bar \ureq=\hat \ureq[0]$ the nominal pellet rate.
The multisine was designed to maximise excitation within actuator limits.
We set $\bar \ureq = \paramSimulationUBar$\,pellet/s and use a flat magnitude spectrum over the designed harmonics, and we ensure $\ureq^k \in [0, \ureq_{\max}]$ for all $k$.
To further increase excitation power, we optimised the phases $\angle \hat \ureq[m_i]$ by minimising the crest factor~\cite{Pintelon2012}.
We choose harmonic indices $m_i \in \{1,3,7,11,19,25\}$ with a fundamental frequency $f_0 = 1/7$\,Hz, leading to excited frequencies $f_i = m_i f_0$.
The experiment spans $35$\,s, consisting of five periods of the fundamental period $T_0 = 1/f_0 = 7$\,s, each sampled at $\Ts = 1$\,ms, giving $N = 7000$ samples/period.
To avoid initial transient effects, the first period is discarded.
The Fourier coefficients used are estimated from the final four periods with the LPM.

\begin{figure*}[!t]
    \centering
    \includegraphics[width=\textwidth]{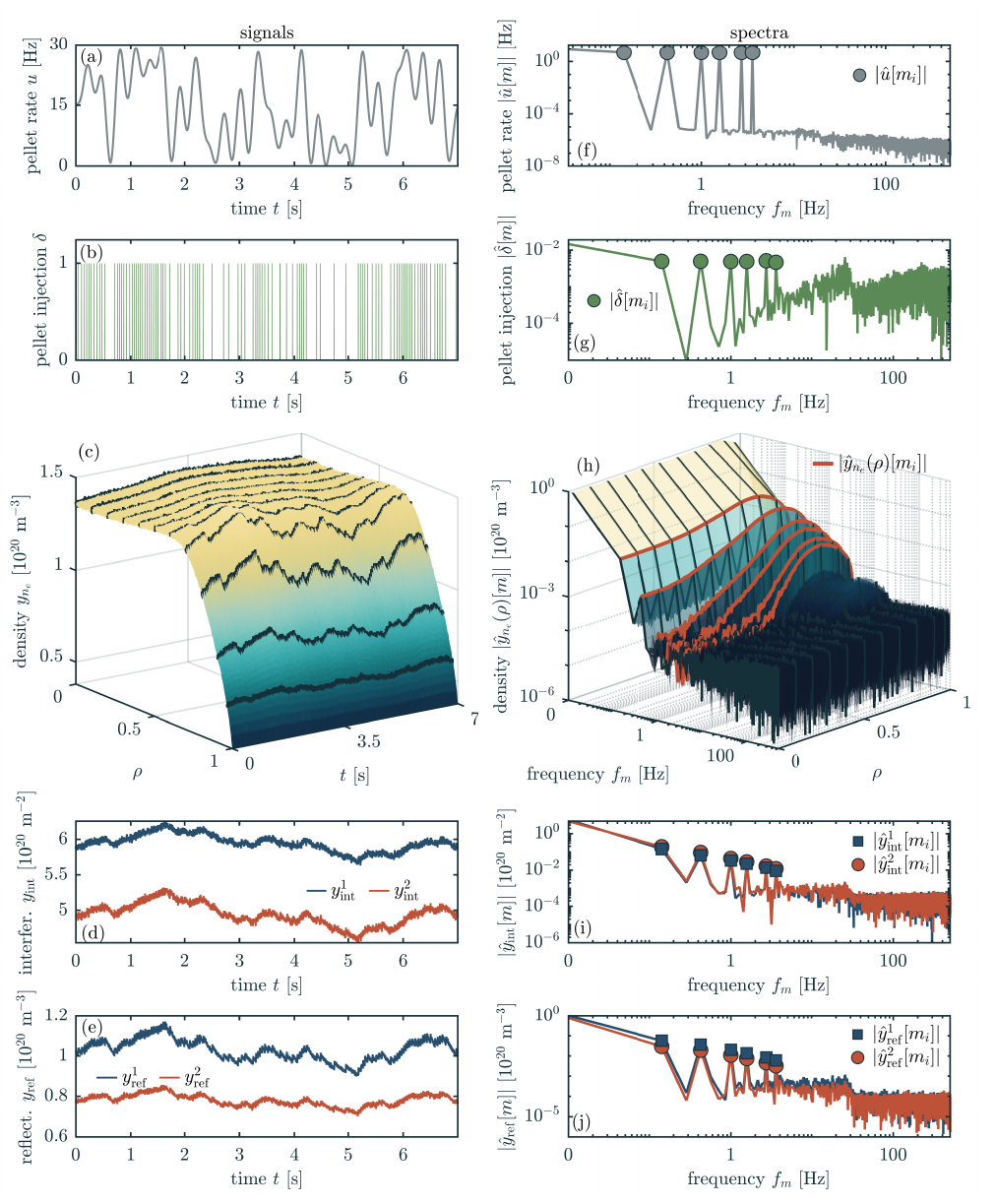}
    \caption{
        Multisine perturbation experiment: time-domain signals (a--e) and corresponding amplitude spectra (f--j).
        (a) Pellet rate $\ureq$, (b) realised injection sequence $\delta^k$, (c) density profile $y_{n_e}$, (d) interferometer $y_{\Int}$, (e) reflectometer $y_{\REF}$.
        In (d), (e), (i), and (j), blue denotes the first output channel and red the second output channel.
        In the spectra (f--j), markers indicate the identified DFT coefficients $\hat z[m_i]$, plotted at the corresponding excited frequencies $f_i=m_i f_0$ used for identification.
    }
    \label{fig:perturbation_experiment}
\end{figure*}

\Cref{fig:perturbation_experiment} shows the multisine perturbation experiment and resulting input-output dataset.
The pellet-rate $\ureq^k$ stays within bounds (\cref{fig:perturbation_experiment} (a)) and excites the perturbed harmonics (f).
The periodic pellet sequence $\delta^k$ (b) retains the perturbed harmonics, and includes nonlinear high-frequency quantisation noise (g).

The density profile shows a periodic response at the excited frequencies across $\rho$ (c).
However, pellet discreteness causes fast, localised disturbances, most visible near the deposition region ($\rho\approx 0.8$).
As these disturbances propagate, transport attenuates the high-frequency components away from the deposition location.
This appears in the spectrum (h): the density-profile response decreases with increasing frequency and with increasing distance from the deposition region.
Thus, the response mainly captures slow, global dynamics relevant to long-horizon density prediction.
Discrete-pellet effects occur on faster time scales and in local regions.

The sensor outputs are shown in (d--e), both featuring clear excitation at the perturbed frequencies.
Pellet quantisation effects are visible in $\delta^k$ and locally in $y_{n_e}$ (g--h), but these are mainly masked by noise in the diagnostic spectra (i--j).

\subsection{Reduced-order density representation}
The density profile $y_{n_e}^k$ is defined on a spatial grid of $n_\rho=\paramSimulationNRho$ points.
Identifying a model directly on this grid would yield a high-dimensional system that is impractical for real-time observer, MPC, and safety filter computations.
We therefore construct a reduced-order basis: a small set of spatial shapes whose weighted sum represents the dominant pellet-driven density perturbations in a low-dimensional subspace of dimension $n_x \ll n_\rho$.

Identification is performed in perturbation coordinates about the nominal pellet rate $\bar{\ureq}$ and the JINTRAC scenario.
We decompose signals into mean and perturbation components: $\ureq^k = \bar \ureq + \tilde \ureq^k$, $y_{n_e}^k = \bar y_{n_e} + \tilde y_{n_e}^k$, $y^k = \bar y + \tilde y^k$.
According to the DFT convention defined in \cref{sec:multisine_perturbation}, only the DC bin ($m=0$) contains the mean component.
For an arbitrary signal $z(t)$, for all $m \neq 0$, $\hat z[m] = \widehat{\tilde z}[m]$.
As the multisine excites only nonzero harmonics, we write $\hat z[m_i]$ for these perturbation harmonics.

We construct a reduced-order basis directly from the density response at the perturbed harmonics $\{m_i\}_{i=1}^{M}$, avoiding noisy time-domain snapshots used in proper orthogonal decomposition (POD)~\cite{Chatterjee2000} and yielding a purely frequency-domain method with good SNR.

We collect the density spectrum at the perturbed harmonics in the complex snapshot matrix
\begin{equation}
    \hat Y_{n_e} =
    \left[
    \begin{array}{cccc}
        \hat y_{n_e}[m_1] & \hat y_{n_e}[m_2] & \cdots & \hat y_{n_e}[m_M]
    \end{array}
    \right]
    ,
    \label{eq:Yhat_ne}
\end{equation}
where $\hat y_{n_e}[m_i]\in\mathbb{C}^{n_\rho}$ denotes the DFT coefficient of the noisy reconstructed density profile $y_{n_e}^k$ at harmonic index $m_i$, such that $\hat Y_{n_e} \in \mathbb{C}^{n_\rho\times M}$.
Since we aim for a real reduced basis, we form a real snapshot matrix by concatenating real and imaginary parts,
\begin{equation}
    Y_{n_e,\mathrm{ReIm}} =
    \left[
    \begin{array}{cc}
        \mathrm{Re}\,(\hat Y_{n_e}) & \mathrm{Im}\,(\hat Y_{n_e})
    \end{array}
    \right]
    \in \mathbb{R}^{n_\rho\times 2M}.
    \label{eq:Yne_ReIm}
\end{equation}
We compute the singular value decomposition (SVD) as
\begin{equation}
    Y_{n_e,\mathrm{ReIm}} = U \Sigma V^\top,
    \label{eq:svd_Yne}
\end{equation}
and define the reduced-order basis $\Phi_x\in\mathbb{R}^{n_\rho\times n_x}$ as the first $n_x$ columns of $U$.
This yields an orthonormal basis satisfying $\Phi_x^\top \Phi_x = I_{n_x}$ and minimises the Frobenius-norm projection error
\begin{equation}
    \left\|Y_{n_e,\mathrm{ReIm}} - \Phi_x \Phi_x^\top Y_{n_e,\mathrm{ReIm}}\right\|_F
\end{equation}
among all $n_x$-dimensional orthonormal bases, providing the best rank-$n_x$ approximation.
Since $Y_{n_e,\mathrm{ReIm}}\in\mathbb{R}^{n_\rho\times 2M}$, the candidate basis dimension is bounded by the numerical rank of this snapshot matrix.
To determine the model order, we inspect the singular values and select $n_x$ to be small enough to yield a compact model while retaining the dominant modes.
The selected order is $n_x=\paramRomNX$; further details are given in \cref{app:model_order}.

With $\Phi_x$ now fixed, the next step is to obtain the reduced-state spectra at the perturbed harmonics by projecting the density harmonics:
\begin{equation}
    \hat x[m_i] = \Phi_x^\top \hat y_{n_e}[m_i], \qquad i=1,\ldots,M.
    \label{eq:xhatproj}
\end{equation}
The resulting triplets $(\hat x[m_i],\,\hat \ureq[m_i],\,\hat y[m_i])$ then form the frequency-domain regression data used to estimate the reduced-order dynamics in the next section.
Each harmonic index $m_i$ corresponds to the frequency $f_i$.

\subsection{Frequency-domain least-squares identification}
We model the perturbation dynamics by a discrete-time low-order linear state-space system,\textit{i.e.},
\begin{equation}
    x^{k+1}= A_x x^k + B_x \tilde \ureq^k,
    \qquad
    \tilde y^k = C_x x^k.
    \label{eq:dtrom}
\end{equation}
Here $x^k\in\mathbb{R}^{n_x}$ is the reduced state, $\tilde \ureq^k\in\mathbb{R}$ is the pellet-rate deviation, and $\tilde y^k\in\mathbb{R}^{p}$ is the perturbed output.
The matrices $A_x \in \mathbb{R}^{n_x \times n_x}$, $B_x \in \mathbb{R}^{n_x}$, and $C_x \in \mathbb{R}^{p \times n_x}$ are identified from the multisine frequency-response data.
We assume no direct feedthrough from $\tilde \ureq^k$ to $\tilde y^k$.
For each perturbed harmonic $m_i$ from \cref{sec:multisine_perturbation} the discrete-time angular frequency is $\omega_i = 2\pi f_i \Ts$.
Taking the discrete-time Fourier transform of \eqref{eq:dtrom} yields, at each perturbed harmonic $m_i$,
\begin{equation}
    \left[
    \begin{array}{c}
        e^{j\omega_i} \hat x[m_i] \\
        \hat y[m_i]
    \end{array}
    \right]
    = H
    \left[
    \begin{array}{c}
        \hat x[m_i] \\
        \hat \ureq[m_i]
    \end{array}
    \right],
    \quad
    i = 1,\ldots,M,
    \label{eq:freqeq}
\end{equation}
where the real matrix
\begin{equation}
    H =
    \left[
    \begin{array}{cc}
        A_x & B_x \\
        C_x & 0
    \end{array}
    \right]
    \label{eq:GammaDef}
\end{equation}
collects the unknown reduced-order matrices.
The lower-right block is fixed to zero to encode the no-feedthrough assumption. 
To estimate $H$, we form regression pairs at each perturbed harmonic.
For $i=1,\ldots,M$, define
\begin{equation}
    z_i =
    \left[
    \begin{array}{c}
        e^{j\omega_i} \hat x[m_i] \\
        \hat y[m_i]
    \end{array}
    \right],
    \qquad
    w_i =
    \left[
    \begin{array}{c}
        \hat x[m_i] \\
        \hat \ureq[m_i]
    \end{array}
    \right].
    \label{eq:zw_def}
\end{equation}
\Cref{eq:freqeq} is then $z_i = H w_i$.
Because $H$ is real-valued, we split the real and imaginary parts of $z_i$ and $w_i$ into separate columns.
This forms a real-valued least-squares problem. 
We define
\begin{equation}
    Z =
    \left[
    \begin{array}{c}
        \mathrm{Re}(z_1) \,\cdots\, \mathrm{Re}(z_M) \,\, \mathrm{Im}(z_1) \,\cdots\, \mathrm{Im}(z_M)
    \end{array}
    \right]
    \label{eq:Z_stack},
\end{equation}
\begin{equation}
    W =
    \left[
    \begin{array}{c}
        \mathrm{Re}(w_1) \, \cdots \, \mathrm{Re}(w_M) \,\, \mathrm{Im}(w_1) \, \cdots \, \mathrm{Im}(w_M)
    \end{array}
    \right]
    \label{eq:W_stack}
\end{equation}
with $Z\in \mathbb{R}^{(n_x+p)\times 2M}$ and $W\in \mathbb{R}^{(n_x+1)\times 2M}$. We then compute the least-squares estimate
\begin{equation}
    H \approx Z W^\dagger,
    \label{eq:Gamma_LS}
\end{equation}
where $(\cdot)^\dagger$ denotes the Moore--Penrose pseudoinverse.
The regression \eqref{eq:Gamma_LS} is structurally analogous to dynamic mode decomposition with control (DMDc)~\cite{Proctor2016}, which fits $(A_x,B_x)$ to time-domain snapshot pairs by the same least-squares form.
Here the regression is restricted to the excited multisine harmonics, where the input energy is concentrated and the SNR is highest, and $C_x$ is identified jointly with $(A_x, B_x)$ from the reduced-order state and output spectra.
Partitioning $ H$ according to \eqref{eq:GammaDef} yields the identified reduced-order model $( A_x, B_x, C_x)$:
\begin{equation}
    {\scriptstyle
    A_x = \left[\begin{array}{cccc}
             0.9987 &  -0.0006 &  -0.0001 &  -0.0050\\
            -0.0009 &   0.9993 &  -0.0008 &   0.0012\\
            -0.0006 &  -0.0011 &   0.9974 &  -0.0003\\
             0.0002 &   0.0003 &   0.0013 &   0.9931\\
    \end{array}\right],
    }
\end{equation}
\begin{equation}
    {\scriptstyle
    B_x = 10^{-5}\left[\begin{array}{c}
                15.8634\\
                3.8580\\
                5.4558\\
                -1.4049
        \end{array}\right],
    }
\end{equation}
\begin{equation}
    {\scriptstyle
        C_x = \left[
            \begin{array}{cccc}
                0.2788 &  -0.2105 &   0.1317 &  -0.0208\\
                0.3918 &  -0.1066 &  -0.0714 &   0.0483\\
                0.1298 &   0.0599 &   0.0936 &  -0.0257\\
                0.0675 &   0.0340 &   0.0539 &  -0.0064
            \end{array}
        \right].
    }
\end{equation}

Next, we verify that the identified system has the properties required for control and state estimation.
The eigenvalues of $A_x$ lie inside the unit circle, indicating that the dynamics of $x$ are stable.
Furthermore, the system  $(A_x,B_x,C_x)$ is controllable and observable~\cite{Hespanha2002}.
This means that the pellet injection controller can regulate the reduced-order modes $x$, and an observer can estimate $x$ from measurements.

The basis $\Phi_x$ lifts the reduced model to profile coordinates via $\tilde n_e^k \approx \Phi_x x^k$:
\begin{equation}
    \tilde n_e^{k+1} = A_{n_e} \tilde n_e^k + B_{n_e} \tilde \ureq^k,
    \qquad
    \tilde y^k = C_{n_e} \tilde n_e^k,
    \label{eq:dtlift}
\end{equation}
with lifted operators approximated as
\begin{equation}
    A_{n_e} \approx \Phi_x  A_x \Phi_x^\top,
    \quad
    B_{n_e} \approx \Phi_x  B_x,
    \quad
    C_{n_e} \approx  C_x \Phi_x^\top.
    \label{eq:liftedABC}
\end{equation}
Here $A_{n_e}\in\mathbb{R}^{n_\rho\times n_\rho}$, $B_{n_e}\in\mathbb{R}^{n_\rho\times 1}$, and $C_{n_e}\in\mathbb{R}^{p\times n_\rho}$.
The controllers and observers work with the reduced-order matrices $(A_x, B_x, C_x)$.
The lifted operators can be used for interpretation or comparison between operating conditions, \textit{e.g.}, deposition estimation, see \cref{app:red_model_id_details}.

\subsection{Disturbance model identification}
\label{sec:phid_cd}
The perturbation basis $\Phi_x$ captures the dominant pellet-driven dynamics $\tilde y_{n_e}^k$ around the nominal flat-top condition.
However, the steady-state profile $\bar y_{n_e}$ does not necessarily lie in the span of $\Phi_x$.
Therefore, we reconstruct the profile and measurements using two subspaces,
\begin{equation}
    y_{n_e}^k \approx \Phi_x x^k + \Phi_d d^k,
    \qquad
    y^k \approx C_x x^k + C_d d^k,
    \label{eq:two_subspaces}
\end{equation}
where $\Phi_x \in \mathbb{R}^{n_\rho\times n_x}$ is the perturbation basis, $\Phi_d \in \mathbb{R}^{n_\rho\times n_d}$ is a disturbance basis with coefficients $d^k \in \mathbb{R}^{n_d}$, and $C_d \in \mathbb{R}^{p\times n_d}$ maps the disturbance output.

We model the disturbances as slowly varying, \textit{i.e.},
\begin{equation}
    d^{k+1} = d^k + w_d^k,
    \label{eq:dw}
\end{equation}
except for process noise $w_d^k\in\mathbb{R}^{n_d}$.
An estimate of the $w_d^k$ covariance is used by the observer.
A larger covariance allows more freedom for $d^k$.
This lets the observer track slow offset changes in the density profile and diagnostic outputs, which is the mechanism used for offset-free MPC~\cite{Maeder2009}.

The disturbance basis $\Phi_d$ and the output operator $C_d$ are identified from temporal snapshot matrices by removing the pellet-driven perturbation captured by $\Phi_x$ and applying a truncated SVD to the remaining profile and diagnostic residuals.
The construction is given in \cref{app:disturbance_basis_construction}.
After analysing the truncation error, we set $n_d = \paramRomND$.
This gives the output disturbance matrix
\begin{equation}
    C_d = \left[
            \begin{array}{ccccc}
                0.3364 &
                0.2793 &
                0.0581 &
                0.0441
            \end{array}
        \right]^\top,
\end{equation}
and a nominal disturbance coefficient $\bar{d}=17.7$.
The single disturbance mode primarily represents the dominant steady-state profile for this scenario.
Other operating conditions or sensor drifts may require a larger number of disturbance states.

This procedure does not require knowledge of the original diagnostic model $C$.
It uses only noisy data $(y_{n_e}^k, y^k)$, the identified matrices $(\Phi_x,C_x)$.

\subsection{Discrete pellet model derivation}
\label{sec:ZOH}
The model in \eqref{eq:dtrom} describes the density response to pellet-rate deviations $\tilde \ureq^k$\,[pellet/s].
For discrete-pellet prediction, a model using the discrete-pellet actuation $\delta^k\in\{0,1\}$ [pellet/sample] is required.
This is achieved by scaling the pellet-rate input matrix $B_x$ by the sampling period $\Ts$ to convert the input units from pellets per second to pellets per sample:
\begin{equation}
     B_\delta = \Ts^{-1}  B_x.
    \label{eq:Bdelta_def}
\end{equation}
Next, the average pellet/sample rate is defined as $\bar\ureq\Ts$, which defines the pellet sequence deviation:
\begin{equation}
    \tilde\delta^k = \delta^k - \bar\ureq\Ts.
    \label{eq:tilde_delta}
\end{equation}
The discrete-pellet model is then obtained by substituting \eqref{eq:Bdelta_def} and \eqref{eq:tilde_delta} into \eqref{eq:dtrom}, yielding
\begin{equation}
    x^{k+1} =  A_x x^k +  B_\delta \tilde \delta^k, \qquad \mathrm{ with}
    \qquad
    \tilde y^{k} =  C_x x^k.
    \label{eq:zoh_pellet}
\end{equation}

\begin{figure*}[!t]
    \centering
    \includegraphics[width=0.96\linewidth]{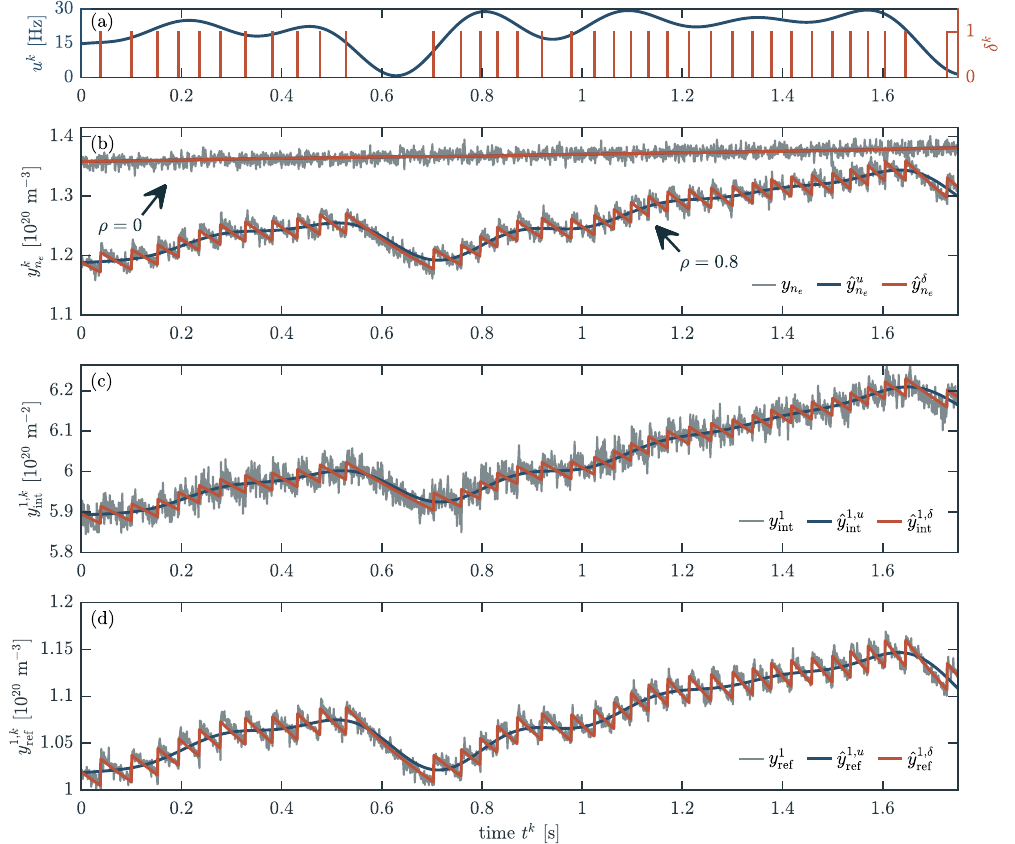}
    \caption{
        Time-domain verification of the identified pellet-rate and discrete-pellet models under the multisine perturbation.
        (a) Pellet-rate command $\ureq^k$ and realised pellet sequence $\delta^k$ used as inputs to \eqref{eq:dtrom} and \eqref{eq:zoh_pellet}, respectively.
        (b) Noisy reconstructed density profile $y_{n_e}^k$ and predictions at $\rho=0$ and $\rho=0.8$.
        (c)--(d) Noisy diagnostic responses and predictions for the first interferometer and first reflectometer channel.
        Grey lines show the JINTRAC-based signals with additive noise, blue lines show the pellet-rate-model prediction $\hat y^{u}$ from \eqref{eq:dtrom}, and red lines show the discrete-pellet-model prediction $\hat y^{\delta}$ from \eqref{eq:zoh_pellet}.
    }
    \label{fig:validation_models}
\end{figure*}

\subsection{Model validation}
\label{sec:model_validation}
We validate both models by open-loop simulation using the same inputs as the JINTRAC experiment, comparing predictions to the noisy signals used for identification.
The validation is locally valid at the identified flat-top scenario.
For validation, we choose the initial state by projecting the JINTRAC density perturbation at the start of the experiment, $x^0 = \Phi_x^\top \tilde y_{n_e}^0$.
The nominal profile and output offsets are approximated by $\bar y_{n_e} \approx \Phi_d \bar{d}$ and $\bar y \approx C_d \bar{d}$, where $\bar{d}$ is the nominal disturbance.

For the pellet-rate model, the input is the perturbed pellet rate: $\tilde \ureq^k = \ureq^k - \bar \ureq$.
The model evolves as:
\begin{equation}
    \begin{array}{l}
        x^{k+1} = A_x x^k + B_x \tilde \ureq^k,\\
        \hat y_{n_e}^k = \Phi_x x^k + \Phi_d \bar d,\\
        \hat y^k = C_x x^k + C_d \bar d.
    \end{array}
\end{equation}

For the discrete-pellet model, the simulation input is the perturbed pellet sequence $\tilde \delta^k = \delta^k - \bar \ureq \Ts$:
\begin{equation}
    \begin{array}{l}
        x^{k+1} = A_x x^k + B_\delta \tilde \delta^k,\\
        \hat y_{n_e}^k = \Phi_x x^k + \Phi_d \bar d,\\
        \hat y^k = C_x x^k + C_d \bar d.
    \end{array}
\end{equation}

\Cref{fig:validation_models} compares both open-loop model predictions with the JINTRAC signals used for identification.
\Cref{fig:validation_models}(a) shows the pellet-rate input $\ureq^k$ and the realised pellet sequence $\delta^k$ generated by the quantiser during the multisine perturbation experiment.
\Cref{fig:validation_models}(b) compares predicted and simulated density responses at $\rho=\{0,0.8\}$.
Both models capture the slow core response and the main low-frequency perturbations in the edge.
The difference appears near the deposition region: the pellet-rate model averages over individual pellet events because it is driven by the averaged rate, whereas the discrete-pellet model reproduces the local pellet disturbances because it is driven by the realised injection sequence.

\Cref{fig:validation_models}(c--d) compare the predicted and simulated diagnostic responses.
Both models match the dominant low-frequency diagnostic behaviour.
The discrete-pellet model additionally captures pellet-level features where they are visible in the diagnostics, consistent with its intended use for short-time, pellet-level prediction.

\subsection{Implications for control.}
The discrete-pellet model predicts the deposition region but requires the future pellet sequence, which is computationally expensive to optimise over long horizons because the pellet decisions are binary at each sampling instant.
The pellet-rate model captures the low-frequency response with a linear input suitable for optimisation.
Therefore, the pellet-rate model is suitable for long-horizon control, while the discrete-pellet model is appropriate for pellet-level predictions in the safety filter and observer.

\section{Observer design}
\label{sec:observer}

This section develops a density profile observer for the closed-loop architecture in \cref{fig:control_objective}.
The observer reconstructs the electron density profile from the noisy measurement vector $y^k$ and injection sequence $\delta^k$.
The observer is based on the identified discrete-pellet model $(\Phi_x,A_x,B_\delta,C_x)$ and the disturbance model $(\Phi_d,C_d)$.
The state $x^k$ captures the perturbation dynamics in the space of $\Phi_x$, and $d^k$ captures slowly varying offsets in $\Phi_d$.

Together, these models reconstruct the full density profile and the predicted diagnostic signals as
\begin{equation}
    \begin{array}{rl}
        n_e^k &\approx \Phi_x x^k + \Phi_d d^k,\\
        y^k &\approx C_x x^k + C_d d^k.
    \end{array}
    \label{eq:ne_two_subspace_obs2}
\end{equation}
This reconstruction is required for offset-free MPC, as the disturbance state $d^k$ acts as an integrating disturbance that eliminates the steady-state tracking error~\cite{Maeder2009}, and for evaluation of profile-dependent constraints, such as the edge-density limit.

\subsection{Extended state Kalman filter}
The observer is a steady-state Kalman filter on an extended state combining pellet-driven dynamics and disturbance.
We define the extended state as
\begin{equation}
    \xe^k =
    \left[
        \begin{array}{c}
            x^k\\
            d^k
        \end{array}
    \right]
    \in\mathbb{R}^{n_x+n_d}.
\end{equation}
The prediction and measurement models become
\begin{equation}
    \xe^{k+1} =
    A_{\mathrm{e}}\xe^k
    +
    B_{\mathrm{e}}\tilde\delta^{k}
    +
    w^k,
    \label{eq:aug_dyn_obs}
\end{equation}
\begin{equation}
    y^k =
    C_{\mathrm{e}}\xe^k
    +
    v^k,
    \label{eq:aug_meas_obs}
\end{equation}
the input $\tilde \delta^k$ is defined in \eqref{eq:tilde_delta}; $w^k$ captures unmodelled dynamics and disturbance drift, and $v^k$ diagnostic noise.

The extended matrices are
\begin{equation}
    A_{\mathrm{e}} =
    \left[
        \begin{array}{cc}
            A_x & 0\\
            0 & I
        \end{array}
    \right],
\quad
    B_{\mathrm{e}} =
    \left[
    \begin{array}{c}
        B_\delta\\
        0
    \end{array}
    \right],
\quad
    C_{\mathrm{e}} =
    \left[
        \begin{array}{cc}
            C_x & C_d
        \end{array}
    \right].
\end{equation}

The process and measurement noise covariances $Q=\mathrm{cov}(w^k)$ and $R=\mathrm{cov}(v^k)$ are fixed offline from diagnostic noise levels and identification residuals.
With constant system matrices and noise statistics, the Kalman gain converges to a steady-state value $K_\infty$~\cite{Simon2006}; the covariance recursion and tuning procedure are given in \cref{app:kalman_covariance}.
We use the standard filtering notation $z^{a|b}$ for a prediction or estimate of $z$ at time index $a$, conditioned on measurements available up to and including time index $b$.
Thus $\hxe^{k|k-1}$ is the one-step-ahead prediction before using the measurement $y^k$, whereas $\hxe^{k|k}$ is the corrected estimate after the measurement update at time $k$.
The observer reduces to a prediction step
\begin{equation}
    \hxe^{k|k-1} = A_{\mathrm{e}}\hxe^{k-1|k-1} + B_{\mathrm{e}}\tilde\delta^{k-1},
    \label{eq:kf_predict}
\end{equation}
and a measurement update step
\begin{equation}
    \hxe^{k|k} = \hxe^{k|k-1} + K_\infty\!\left(y^k - C_{\mathrm{e}}\hxe^{k|k-1}\right).
    \label{eq:kf_update}
\end{equation}

With the noise covariances and gain $K_\infty$ fixed, the estimated density profile is obtained from the corrected extended state $\hxe^{k|k}$ as
\begin{equation}
    \hat n_e^{k|k} = \Phi_x \hat x^{k|k} + \Phi_d \hat d^{k|k}.
    \label{eq:profile_reconstruction_obs}
\end{equation}

\section{Control design}
\label{sec:control}

This section develops the control layer in \cref{fig:control_objective} for density regulation with pellet fuelling under an edge-density constraint.
The design uses the time-scale separation identified in \cref{sec:identification}.
Slow global density evolution is handled by a tracking MPC (\cref{sec:rt_mpc}) that optimises the pellet rate over a long horizon using the identified pellet-rate model.
A predictive safety filter (\cref{sec:sf}) handles the discrete-pellet injections, screening individual pellet requests against the edge-density limit using the identified discrete-pellet model.

The plant, observer, and safety filter use a $\Ts\,{=}\,1\,\mathrm{ms}$ sampling period to resolve individual pellet requests and their fast local density response.
The MPC regulates the slower global density evolution through the pellet rate on a coarser grid with period $T_{\mathrm{mpc}}\,{=}\,N_{\mathrm{s}}\Ts$, where $N_{\mathrm{s}}\,{\in}\,\mathbb{N}$ is the number of samples between MPC updates.
At each update it computes a pellet request rate over a fixed horizon of $N_{\mathrm{c}}\,{\in}\,\mathbb{N}$ coarse time-grid steps.
The pellet quantiser (\cref{sec:quantiser}) converts this rate into binary requests $\dreq^k \in \{0,1\}$ at the base time-grid rate, and the safety filter accepts or rejects each request to produce the injection $\delta^k\,{\in}\,\{0,1\}$ applied to the plant.
Both the MPC and safety filter use $\hat x^{k|k}$ and $\hat d^{k|k}$ of the observer estimate $\hxe^{k|k}$ for their predictions.
The same conditioning notation is used below: $x^{i|k}$ denotes the state predicted $i$ coarse MPC steps ahead from the information available at update time $k$, while $x^{k+j|k}$ denotes the fine-grid state predicted $j$ base samples after time $k$ in the safety filter.

\subsection{Reference tracking MPC}
\label{sec:rt_mpc}
We adopt tracking MPC with artificial references, based on~\cite{Krupa2024}, using the core line-integrated density $y_{\Int^1}$ as the controlled signal and the reference $r^k$\,[$10^{20}$\,m$^{-2}$] as its target.
The reference may be unreachable, as the requested core density can require a pellet rate that drives the edge density above $n_e^{\mathrm{lim}}$ or exceeds the maximum rate $\ureq_{\max}$, so $r^k$ may not correspond to any admissible steady state.
Feasibility of the QP is determined by its constraints, whereas the reference enters the cost; an unreachable reference can be a problem because recursive feasibility relies on a terminal constraint.
In a standard tracking MPC this terminal constraint forces the predicted terminal state to the target steady state, so if $r^k$ is not an admissible steady state the terminal set is empty and the QP becomes infeasible.

Artificial references resolve this by decoupling the terminal constraint from the reference.
An admissible artificial steady state $(x_a,u_a)$ is introduced as an additional optimisation variable, constrained to respect the pellet-rate bounds and the edge-density constraint, and the terminal constraint is imposed relative to $(x_a,u_a)$ rather than $r^k$.
Because an admissible $(x_a,u_a)$ always exists, the terminal set is non-empty and recursive feasibility holds for any initial state in the feasible region, regardless of whether $r^k$ is achievable.
The cost drives the predicted trajectory towards $(x_a,u_a)$ while penalising the mismatch between the artificial reference $r_a$ and $r^k$, so an unreachable $r^k$ incurs a tracking-error cost, and the controller settles at the admissible steady state closest to $r^k$~\cite{Krupa2024}.

The MPC prediction model is derived from the identified pellet-rate model \eqref{eq:dtrom} on the base time grid.
We form a fixed coarse grid prediction model by lifting the dynamics over $N_{\mathrm{s}}$ steps of the base grid, with a constant pellet rate over each coarse step.
Let $i$ denote the coarse time-grid index, with $t^i\,{=}\,iT_{\mathrm{mpc}}$.
The lifted model is
\begin{equation}
    x^{i+1} = A_{\mathrm{c}} x^{i} + B_{\mathrm{c}} \tilde u^{i},
    \label{eq:mpc_lifted_model}
\end{equation}
with
\begin{equation}
    A_{\mathrm{c}} = A_x^{N_{\mathrm{s}}},
    \qquad
    B_{\mathrm{c}} =
    \sum_{j=0}^{N_{\mathrm{s}}-1} A_x^{j} B_x.
    \label{eq:mpc_lifted_mats}
\end{equation}
We set $N_{\mathrm{s}}\,{=}\,\paramControllerNS$, so $T_{\mathrm{mpc}}\,{=}\,\paramControllerNS\,\mathrm{ms}$.
At $\ureq_{\max}\,{=}\,30\,\mathrm{Hz}$ the minimum inter-pellet interval is $T_{\min}\,{=}\,\ureq_{\max}^{-1} > T_{\mathrm{mpc}}$, ensuring that after each pellet injection the MPC reoptimises the pellet rate before the next injection.

The optimisation variable is the centred pellet rate
\begin{equation}
    \tilde u^{i} := \ureq^{i} - \bar \ureq,
    \label{eq:u_def}
\end{equation}
where $\bar\ureq$ is the nominal operating pellet rate, and $\ureq^{i} = \tilde u^{i} + \bar \ureq$ is the pellet rate applied to the quantiser.
The centred input is constrained by
\begin{equation}
    \mathcal{U} = \left\{ \tilde u \in \mathbb{R} : -\bar\ureq \leq \tilde u \leq \ureq_{\max} - \bar \ureq \right\}.
    \label{eq:U_set}
\end{equation}

Predictions are initialised with the observer estimate,
\begin{equation}
    x_0 = x^{0|k} = \hat x^{k|k}, \qquad d_0 = d^{i|k} = \hat d^{k|k},
    \label{eq:mpc_init}
\end{equation}
where the disturbance state is constant over the horizon, assuming that it varies slowly relative to $N_{\mathrm{c}}$.
The predicted line-integrated density for tracking is
\begin{equation}
    y^{i|k}_{\Int^1} =
    e_{\Int^1}^\top
    \left(
    C_x x^{i|k} + C_d d_0
    \right),
    \label{eq:mpc_chord_pred}
\end{equation}
where $e_{\Int^1}^\top C_x$ is the row of $C_x$ corresponding to the first interferometer chord, with $e_{\Int^1}$ a unit selector vector.

The edge-density constraint is imposed on the reconstructed profile through $(\Phi_x,\Phi_d)$.
Let $e_{\mathrm{edge}}^\top$ select the grid point corresponding to $\rho_{\mathrm{edge}}$.
We define
\begin{equation}
    a_x^\top := e_{\mathrm{edge}}^\top \Phi_x,
    \qquad
    a_d^\top := e_{\mathrm{edge}}^\top \Phi_d.
    \label{eq:ax_ad_def}
\end{equation}
The density constraint becomes, with constant $d_0$
\begin{equation}
    a_x^\top x^{i|k} \leq n_{e}^{\mathrm{lim}} - a_d^\top d_0,
    \qquad
    i = 0,1,\ldots,N_{\mathrm{c}}.
    \label{eq:edge_constraint_pred}
\end{equation}

To obtain an invariant terminal set, we assume the disturbance estimate satisfies known bounds $d_0 \in \mathcal{D}$.
The tightened set $\bar{\mathcal{X}}_e$ is constructed so that $x \in \bar{\mathcal{X}}_e$ implies \eqref{eq:edge_constraint_pred} for all admissible disturbances.
Its construction from the disturbance bounds is given in \cref{app:constraint_tightening}.

At each MPC update, we optimise the predicted state sequence $\left(x^{0|k},\ldots,x^{N_{\mathrm{c}}|k}\right)$, the input sequence $\left(\tilde u^{0|k},\ldots\right.$ $\left.\tilde u^{N_{\mathrm{c}}-1|k}\right)$, and the artificial steady state $(x_a,u_a)$.
The artificial steady state satisfies the steady-state constraint
\begin{equation}
    (I - A_{\mathrm{c}})x_a - B_{\mathrm{c}}u_a = 0
    \label{eq:ss_eq}
\end{equation}
and the admissibility constraints $(x_a,u_a) \in \bar{\mathcal{X}}_e \times \mathcal{U}$, which will be part of the terminal constraints.

The artificial reference is the steady-state output
\begin{equation}
    r_a =
    e_{\Int^1}^\top
    \left(
    C_x x_a + C_d d_0
    \right)
    \label{eq:ya_def}
\end{equation}
and the errors are relative to this artificial reference
\begin{equation}
    e_x^{i|k} = x^{i|k} - x_a,\quad e_u^{i|k} = \tilde u^{i|k} - u_a,\quad e_r=r-r_a.
    \label{eq:error_vars}
\end{equation}
Weight matrices penalise these errors.
Let $Q_{\mathrm{c}} \succeq 0$, $R_{\mathrm{c}} \succ 0$, and $S_{\mathrm{c}} \succ 0$ denote the state, input, and tracking error weights.
The cost matrices are set to $Q_{\mathrm{c}}=10\times I\in\mathbb{R}^{n_x\times n_x}$, $R_{\mathrm{c}}=10^{-1}$, and $S_{\mathrm{c}}=2.5\times10^4$, tuned to prioritise reference tracking ($S_{\mathrm{c}}$) while maintaining moderate state-regulation ($Q_{\mathrm{c}}$) and mild input penalisation ($R_{\mathrm{c}}$).

The terminal weight, terminal feedback gain, and terminal set are standard MPC ingredients: after the prediction horizon ends, the cost approximates the remaining infinite-horizon cost under a stabilising feedback law, and constraining the terminal state to a precomputed invariant set guarantees recursive feasibility.
Let $P_{\mathrm{c}} \succ 0$ and $K_{\mathrm{c}}$ denote a stabilising terminal weight and feedback gain computed offline.
We enforce recursive feasibility by a terminal constraint on the terminal coordinate vector
\begin{equation}
    \zeta =
    \left[
    \begin{array}{c}
    e_x^{N_{\mathrm{c}}|k}\\
    x_a\\
    u_a
    \end{array}
    \right]
    \in \mathcal{Z}_f  \subseteq \mathcal{Z}  \subseteq \mathbb{R}^{2n_x+1}.
    \label{eq:terminal_coords}
\end{equation}
Here, $\mathcal{Z}_f$ is an invariant subset of the set of admissible terminal coordinates:
\begin{equation}
    \begin{aligned}
        \mathcal{Z} := \{
        &(x_a,u_a) \in \bar{\mathcal{X}}_e \times \mathcal{U},\\
        &x_a+e_x \in \bar{\mathcal{X}}_e,
        u_a+K_{\mathrm{c}}e_x \in \mathcal{U}
        \}
    \end{aligned}
    \label{eq:terminal_admissible_set}
\end{equation}
Its invariant-set construction is detailed in \cref{app:terminal_set}.

Combining these elements yields the following MPC optimisation problem, given $(x_0,d_0,r)$:
\begin{equation}
    \begin{array}{ll}
    \displaystyle \min_{(x^{i|k})_{i=0}^{N_{\mathrm{c}}},(\tilde u^{i|k})_{i=0}^{N_{\mathrm{c}}-1},x_a,u_a}
    &
    \displaystyle
    \sum_{i=0}^{N_{\mathrm{c}}-1}
    \left(
    \|e_x^{i|k}\|_{Q_{\mathrm{c}}}^2 + \|e_u^{i|k}\|_{R_{\mathrm{c}}}^2
    \right)\\[1mm]
    & +
    \|e_r\|_{S_{\mathrm{c}}}^2
    +
    \|e_x^{N_{\mathrm{c}}|k}\|_{P_{\mathrm{c}}}^2
    \end{array}
\end{equation}
\indent subject to
\begin{equation*}
\begin{array}{l}
    x^{0|k} = x_0,
    \\[1mm]
    x^{i+1|k} = A_{\mathrm{c}}x^{i|k} + B_{\mathrm{c}}\tilde u^{i|k},
    \,
    \forall\, i\in \mathcal{I}_{N_{\mathrm{c}}-1},
    \\[1mm]
    \tilde u^{i|k} \in \mathcal{U},
    \,
    \forall\, i\in \mathcal{I}_{N_{\mathrm{c}}-1},
    \\[1mm]
    a_x^\top x^{i|k} \leq n_e^{\mathrm{lim}} - a_d^\top d_0,
    \,
    \forall\, i\in \mathcal{I}_{N_{\mathrm{c}}},
    \\[1mm]
    (I - A_{\mathrm{c}})x_a - B_{\mathrm{c}}u_a = 0,
    \\[1mm]
    \zeta =\left[
    \begin{array}{c}
    e_x^{N_{\mathrm{c}}|k}\\
    x_a\\
    u_a
    \end{array}
    \right]\in \mathcal{Z}_f,
    \end{array}
\end{equation*}
with $\mathcal{I}_{N_{\mathrm{c}}-1}=\{0,\ldots,N_{\mathrm{c}}-1\}$ and $\mathcal{I}_{N_{\mathrm{c}}}=\{0,\ldots,N_{\mathrm{c}}\}$.
After solving this QP, only $\tilde u^{0|k}$ is applied; the optimisation is repeated at the next iteration.

The QP is formulated with CasADi~\cite{Andersson2019} and solved with OSQP~\cite{Stellato2020} with MATLAB.
The initial guess is warm-started with the shifted previous solution.
The prediction horizon is set to $N_{\mathrm{c}}\,{=}\,\paramControllerNC$, giving a horizon of $\Ts N_{\mathrm{s}} N_{\mathrm{c}}\,{=}\,0.96$\,s.
The coarse grid represents this control horizon with $32$ variables, instead of $960$ variables on the fine grid.
The resulting QP is solved in about $1$~ms on a laptop~(\cref{sec:real-time}), well below the $T_{\mathrm{mpc}}\,{=}\,30$~ms period.

\subsection{Predictive pellet safety filter}
\label{sec:sf}
The MPC provides a pellet rate command to the quantiser; the quantiser and safety filter operate at the base sampling period $\Ts$ to enforce the edge-density constraint for each individual pellet.
At each step, the quantiser produces a binary request $\dreq^k\,{\in}\,\{0,1\}$, which the filter accepts or rejects using the identified discrete-pellet model and the current observer estimates $(x_0,d_0)$.

The discrete-pellet prediction model is
\begin{equation}
    x^{k+1} = A_x x^k + B_\delta \tilde \delta^k,
    \label{eq:sf_model}
\end{equation}
with $\tilde\delta^k$ as defined in \eqref{eq:tilde_delta}.
Over the short safety-filter horizon $N_{\mathrm{sf}}=\paramSafetyFilterNSf$, the disturbance state is fixed at $d^{k+j|k} = d_0$.
With $N_{\mathrm{sf}}\Ts < \ureq_{\max}^{-1}$, at most one pellet falls within the prediction window, so the filter only needs to evaluate the current request.

The predicted edge density is evaluated as
\begin{equation}
    \begin{array}{ll}
    \hat n^{\mathrm{edge},k+j|k}_{e}
    =
    a_x^\top x^{k+j|k} + a_d^\top d_0,
    \end{array}
    \label{eq:sf_edge_pred}
\end{equation}
with $x^{k|k}=x_0$.
The filter predicts whether injecting a pellet at time $k$ is safe.
The current request is applied and future injections are set to zero, \textit{i.e.},
\begin{equation}
    \delta^{k|k} = \dreq^k,
    \quad
    \delta^{k+j|k} = 0,
    \quad
    j = 1,\ldots,N_{\mathrm{sf}}-1.
    \label{eq:sf_sequence}
\end{equation}
This allows the filter to predict $x^{k+j|k}$ for $j = 1,\ldots,N_{\mathrm{sf}}$ from \eqref{eq:sf_model} and evaluate \eqref{eq:sf_edge_pred}.
To account for model and observer errors, the edge-density limit is tightened by a safety margin
\begin{equation}
    \epsilon_{\mathrm{sf}}
    =
    \paramSafetyFilterSafetyMargin\times10^{20}\,\mathrm{m}^{-3}.
\end{equation}
This value is a conservative tuning parameter, and could benefit from a systematic robustness analysis based on the observer error covariance and model uncertainty.

The constraint is evaluated over $j \in \{1,\ldots,N_{\mathrm{sf}}\}$, and we define the Boolean safety filter
\begin{equation}
    \delta^k_{\mathrm{safe}}(x_0,d_0) =
    \left\{
    \begin{array}{ll}
    1, & \hat n^{\mathrm{edge},k+j|k}_{e} \leq n_e^{\mathrm{lim}}-\epsilon_{\mathrm{sf}} \\
       & \quad \forall\, j \in \{1,\ldots,N_{\mathrm{sf}}\},\\
    0, & \mathrm{otherwise}.
    \end{array}
    \right.
    \label{eq:sf_indicator}
\end{equation}
The realised injection applied to the plant is
\begin{equation}
    \delta^k = \dreq^k(x_{\mathrm{q}}^k,u^k)\,\delta^k_{\mathrm{safe}}(\hat x^{k|k},\hat d^{k|k}).
    \label{eq:sf_apply}
\end{equation}
If the filter persistently rejects requests, the effective rate falls below the MPC command; the observer corrects this through $\delta^k$, so the achievable density degrades towards the nearest admissible steady state of the safety filter, without losing recursive feasibility of the MPC.

\noindent\textit{Remark.}
This safety-filter construction relies on a property of this pellet-fuelling problem: rejecting a request applies $\delta^k=0$, so the filter can always choose not to add particles when the edge-density constraint is at risk.
For other switching or hybrid actuators, the prohibited action may not be feasible and must be analysed.

In summary, the MPC solves a convex QP, solvable in real time, on the coarse time grid with artificial references for recursive feasibility, while the safety filter enforces pellet-level constraints on the fast time grid, eliminating integer variables and enabling longer horizons.

\section{Results}
\label{sec:results}

This section evaluates closed-loop density control in JINTRAC for the flat-top STEP scenario described in \cref{sec:process}.
We assess both the performance and the computation times of the observer, safety filter, and MPC.

\subsection{Reference tracking performance}
\begin{figure*}[p]
    \centering
    \includegraphics[width=0.98\textwidth]{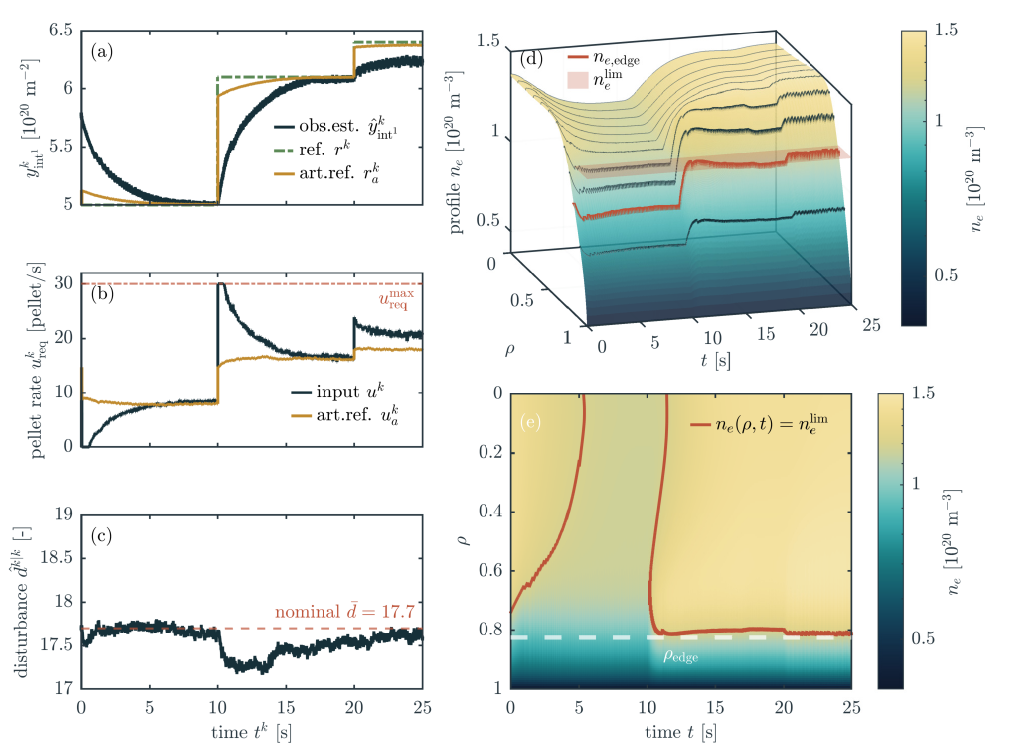}
    \caption{
        Closed-loop density control performance.
        (a) core interferometer reference $r$, artificial reference $r_a$, and estimated chord $\hat y_{\Int^1}$.
        (b) MPC pellet-rate command $u$, artificial steady-state rate $u_a$, and actuator upper bound.
        (c) estimated disturbance state $\hat d$ together with the nominal value $\bar d=17.7$.
        (d) JINTRAC density profile $n_e(\rho,t)$, showing the constrained edge-density trace $n_{e,\mathrm{edge}}$ and the density limit $n_e^{\mathrm{lim}}$.
        (e) the same profile rendered as a heatmap, with the edge radius $\rho_{\mathrm{edge}}$ and the contour of the edge-density limit $n_e^{\mathrm{lim}}$, which stays below the edge radius $\rho_{\mathrm{edge}}$.
    }
    \label{fig:control_performance}
\end{figure*}

\Cref{fig:control_performance} summarises closed-loop performance for a time-varying reference $r^k$ that increases in two steps at $t^k = 10\,\mathrm{s}$ and $t^k = 20\,\mathrm{s}$.
The observer is initialised at the nominal flat-top condition, with initial state $\hat x^{0|0} = 0$ and disturbance estimate $\hat d^{0|0} = \bar d=17.7$ from \cref{sec:phid_cd}.

\Cref{fig:control_performance}(a) shows the tracking performance of the core interferometer reference $r$ by the observer-predicted chord $\hat y_{\Int^1}$, with the artificial reference $r_a$ closely following $r$.
The artificial reference coincides with $r$ when feasible and provides the closest admissible steady state.

\Cref{fig:control_performance}(b) shows the pellet-rate command $u$ produced by the MPC and the artificial reference rate $u_a$.
The MPC drives $u$ towards $u_a$ while satisfying actuator bounds; the rate rises at each step and converges to the steady-state value required to sustain the new target.

\Cref{fig:control_performance}(c) shows the estimated disturbance state $\hat d$.
It stays close to the nominal value $\bar d=17.7$ outside the reference transients and varies during each reference step, absorbing the model--plant mismatch while the reduced-order modes adjust to the new target.
This integrating action is the mechanism by which the observer enables offset-free tracking once the new steady state is reached.

\Cref{fig:control_performance}(d,e) show the density profile evolution $n_e(\rho, t)$ from JINTRAC.
The profile responds slowly to pellet-rate changes, with localised perturbations near the deposition region; the edge density remains below $n_e^{\mathrm{lim}}$.

After $20$\,s, the artificial reference is no longer tracked by the pellet-rate MPC because the edge-density constraint becomes active through the safety filter.
While the reference satisfies the edge-density limit in the pellet-rate model, it is not feasible for the discrete-pellet model.
The safety filter therefore rejects some pellets to maintain constraint satisfaction, leading to the persistent tracking error observed in \cref{fig:control_performance}(a,b).

\subsection{Safety filter performance}

\begin{figure*}[p]
    \centering
    \includegraphics[width=0.98\textwidth]{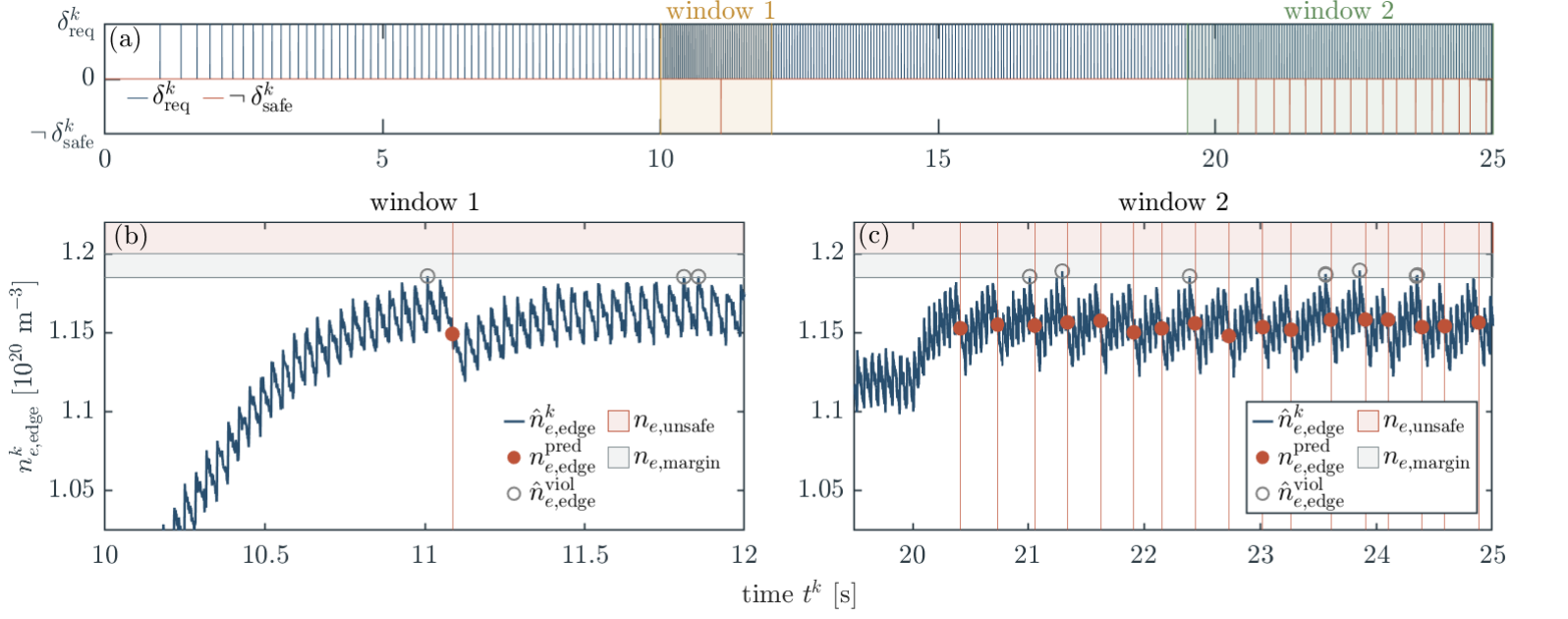}
    \caption{
        Predictive safety filter performance.
        (a) pellet requests $\delta_{\mathrm{req}}$ and unsafe requests $\neg\delta_{\mathrm{safe}}$ over the full simulation;
        zoomed windows for the first (b) and second (c) reference steps, showing that the safety filter rejects pellets to prevent edge-density limit violation ($n_{e,\mathrm{edge}}^{\mathrm{pred}}$).
        However, due to the model and observer uncertainty, some pellet injections slightly violate the tightened safety filter limit $n_e^{\mathrm{lim}} - \epsilon_{\mathrm{sf}}$, marked by $n_{e,\mathrm{edge}}^{\mathrm{viol}}$, demonstrating the need to account for residual observer reconstruction errors.
    }
    \label{fig:safety_filter_performance}
\end{figure*}

\Cref{fig:safety_filter_performance} illustrates how the predictive safety filter enforces the edge-density limit.
\Cref{fig:safety_filter_performance}(a) shows the full sequence of requested pellets $\delta_{\mathrm{req}}^k$ and the corresponding unsafe rejection events $\neg\delta_{\mathrm{safe}}^k$ over the 25-second simulation, with two highlighted windows of interest that coincide with the reference steps.

In the first window (\cref{fig:safety_filter_performance}b), the reference step at $t^k = 10\,\mathrm{s}$ raises the commanded injection rate, driving the edge density towards the limit.
The safety filter rejects a pellet request during the transient to prevent limit violation.
Once the transient settles, the filter accepts the requests and the edge density settles below $n_e^{\mathrm{lim}}$.

In the second window (\cref{fig:safety_filter_performance}c), the reference step at $t^k \approx 20\,\mathrm{s}$ sets a target that pushes the edge density persistently close to the limit.
The safety filter rejects pellets quasi-periodically to prevent limit violation, resulting in a sustained reduction of the effective injection rate below the MPC command.
This is the intended interaction between the safety-filter and MPC, as the density target is infeasible under the edge-density constraint.
Consequently, the safety filter prioritises constraint satisfaction over reference tracking, resulting in the larger tracking error seen in \cref{fig:control_performance}(a,b).

The observer-reconstructed profile is used by the filter for predicted edge-density evaluation; the safety margin $\epsilon_{\mathrm{sf}}$ accounts for residual observer reconstruction errors, as visible in \cref{fig:safety_filter_performance}(b,c) where some pellets briefly cross the tightened bound $n_e^{\mathrm{lim}}-\epsilon_{\mathrm{sf}}$.

Together, the two windows confirm the intended behaviour of the hierarchical architecture.
The MPC regulates the slow density evolution, while the safety filter enforces the edge-density constraint at the pellet level, preserving the convex QP structure at the MPC layer.

\subsection{Real-time feasibility}\label{sec:real-time}
\begin{figure}[!t]
    \centering
    \includegraphics[width=\columnwidth]{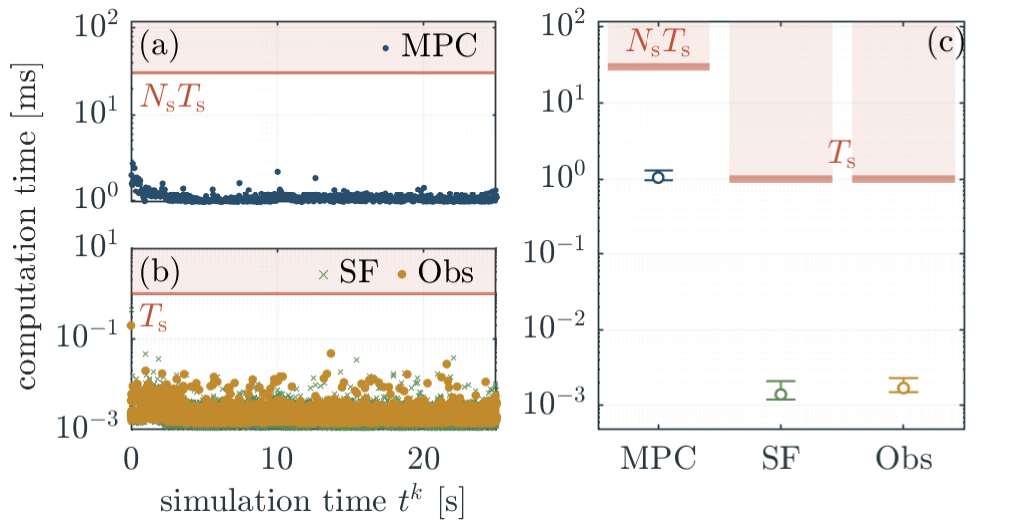}
    \caption{
        Computation times of the real-time deadlines.
        (a) MPC computation time on the coarse time grid;
        (b) safety filter and observer computation times on the fine time grid;
        (c) median, interquartile range, and 5th--95th percentile interval for each component, showing that components compute below their deadline.
    }
    \label{fig:timing}
\end{figure}

\Cref{fig:timing} reports computation times for all three real-time components, benchmarked in MATLAB R2023a on a laptop with an Intel Core i5-1145G7 CPU and 16\,GB of RAM, over the closed-loop simulation.
The MPC QP is formulated with CasADi~\cite{Andersson2019} and solved with OSQP~\cite{Stellato2020} using warm-starting.

\Cref{fig:timing}(a) shows the MPC solve time per coarse time-grid update.
Warm-starting yields consistent solve times across updates.
The median solve time is $1.04\,\mathrm{ms}$.
This is well below the $30\,\mathrm{ms}$ coarse-grid update period.
Note that the coarse time-grid relaxes the timing requirement; this comes at the cost of an actuation delay of up to $N_{\mathrm{s}}\Ts=30\,\mathrm{ms}$, which is acceptable in this case given the slow dynamics of the density profile.

\Cref{fig:timing}(b) shows the computation times for the safety filter and observer.
Both algorithms compute well below the base-grid update period $\Ts = 1\,\mathrm{ms}$.
The observer performs a single Kalman prediction and measurement update using pre-computed matrices.
The safety filter performs a forward simulation over $N_{\mathrm{sf}} = \paramSafetyFilterNSf$ steps.

\Cref{fig:timing}(c) summarises the timing statistics; the narrow intervals confirm low variance and predictable execution times relative to each update period.

By separating the long-horizon MPC from the integer pellet decisions, the controller retains a convex MPC layer while handling pellet-level decisions in the quantiser and safety filter.
This separation is the main distinction from the PTH-MPC approach introduced in \cref{sec:introduction}, which treats pellet discreteness inside the MPC layer through iterative QPs~\cite{Orrico2025}.
Orrico \textit{et al.} use a prediction horizon of $0.409$\,s and report solve times of order $10$\,ms, whereas the controller considered here uses a $0.96$\,s horizon with a median solve time of $1.04$\,ms.
This difference is consistent with the expected computational benefit of moving binary pellet decisions out of the long-horizon MPC layer, although it is not a controlled benchmark because the implementations, hardware, and solver settings differ.
The resulting timing margin can support longer horizons or richer control objectives in future work, including temperature control, additional actuators such as heating, or multiple pellet types with different sizes, fuel species, or doped impurities~\cite{Lord2024}.

\section{Discussion}
\label{sec:discussion}
\label{sec:conclusion}

Future burning-plasma devices such as STEP will rely on pellet injection as a primary actuator for fuelling, and hence for density control.
This paper developed and demonstrated a systematic identification, estimation, and predictive control strategy for regulating density while respecting edge-density limits, using a JINTRAC simulation of a flat-top STEP scenario with the HPI2 model.
The strategy rests on three contributions.

First, pellet-rate multisine perturbations excite the density dynamics, and the resulting frequency-response data are used to obtain reduced-order models for prediction, observer design, and safety filtering.
The identified dynamics reveal a useful time-scale separation: pellet-rate changes drive the slow, global density response, whereas individual pellets create fast, localised perturbations near the deposition region, providing both physical insight and a basis for model reduction.

Second, a hierarchical predictive controller uses this separation.
A pellet-rate MPC with artificial references and an invariant terminal constraint gives a QP formulation with recursive-feasibility guarantees, a property not established in prior pellet-MPC work \cite{Bosman2022,Orrico2025}.
A predictive safety filter handles fast discrete-pellet effects by accepting or rejecting each request after checking the predicted edge density.
Moving integer pellet decisions out of the MPC layer retains a convex QP for long-horizon optimisation; in the tested implementation, the median MPC solve time of $1.04\,\mathrm{ms}$ is well below the $30\,\mathrm{ms}$ update period.

Third, the controller uses reactor-relevant measurements instead of assuming full real-time profile access~\cite{Bosman2022,Orrico2025}, reconstructing the profile from noisy interferometer and reflectometer signals.
Closed-loop simulations show core line-integrated density tracking and edge-density constraint satisfaction under these diagnostic limitations.

A limitation of this method is locality.
The identified models are linearisations of the simulated flat-top operating point, so their validity beyond this regime remains to be quantified.
Repeating the perturbation experiment, either in simulation or on a real device, across several operating conditions would enable a systematic robustness assessment and, if needed, support the construction of LPV~\cite{Morato2020} or robust MPC formulations~\cite{Mayne2016}.
The same perturbations could also support the identification or validation of physics-based and grey-box models, such as RAPDENS~\cite{Blanken2018}, which may extrapolate more naturally across operating points.
Such models require transport coefficients, deposition profiles, and boundary and source terms; these quantities could in turn be identified or validated using the same perturbations~\cite{vanKampen2023}.
Thus, a perturbation experiment on a real tokamak could simultaneously yield a control-oriented prediction model and transport information for physically interpretable modelling.

On the process side, JINTRAC serves as a high-fidelity representation of STEP's density dynamics and provides an environment to develop and pre-validate the control system.
The perturbative identification methodology could also be applied on contemporary devices to validate integrated transport models dynamically by comparing perturbative JINTRAC predictions with measurements~\cite{vanBerkel2026,Derks2026,Valovic2019,Marin2021,Alvarez2026}.
Agreement at operating conditions strengthens the use of JINTRAC in STEP control design, although extrapolation to STEP would still need to be assessed.
Moreover, the identification method relies on an offline reconstruction of the density profile~\cite{Valovic2019,Marin2021,Alvarez2026}, which can be challenging to obtain in practice.

On the diagnostic side, the reflectometer is modelled as a noisy point measurement.
Practical reflectometry instead reconstructs density from microwave-propagation data and can introduce gradient-dependent errors~\cite{Carrard2025}; capturing such effects matters for validating safety-filter margins and observer performance.
In the present scenario, the edge-density limit nearly coincides with a reflectometer channel, so the constraint is observed almost directly; in general, the relevant location may not align with a channel, and the profile reconstruction enforces the constraint while fusing the available diagnostics.
Because the observer combines several diagnostics, precomputing gains for reduced sensor sets could allow continued operation after the loss of an individual diagnostic, providing greater operational robustness than relying on a single measurement.
If offline profile reconstruction proves unreliable, the controller could be formulated directly in terms of diagnostic signals.

On the actuator side, the pellet model should be refined.
The continuous pellet-rate approximation $\delta \approx \Ts\ureq$ is meaningful for dynamics at frequencies well below the effective pellet rate.
As the excitation frequency approaches the corresponding average Nyquist limit, approximately $\bar\ureq/2$, quantisation becomes dominant.
The quantiser used here behaves like a gas-gun injector, producing at most one deterministic pellet per sampling period, whereas a centrifuge injector synchronises injections to periodic launch opportunities~\cite{Ploeckl2025}.
The model also omits pellet time-of-flight delay and pellet-failure probability~\cite{Lang2026}; incorporating these effects in the safety filter would make the controller more robust to pellet-level uncertainties.

Besides the edge-density limit, the online profile reconstruction is valuable for other objectives and constraints.
STEP operates largely non-inductively~\cite{Tholerus2024}.
The bootstrap current~\cite{Peeters2000} and the electron-cyclotron and electron-Bernstein-wave current drive on which it relies~\cite{Biswas2025} depend on the density profile, while edge-density gradients govern impurity transport and influx~\cite{Angioni2014}.
Reconstructing the profile online therefore supports a broader integrated control system; the edge-density constraint considered here is one application.

Finally, the control architecture itself admits several extensions.
Adaptive or time-varying covariance estimates could improve observer performance and inform the conservatism of the safety filter.
The current safety filter design suits this fuelling problem because rejecting a request applies $\delta^k=0$, the conservative action for an upper edge-density constraint; the long-horizon MPC, however, does not explicitly predict future safety-filter interventions.
A more integrated robust or stochastic tracking MPC could propagate the mismatch between pellet-rate commands and accepted discrete injections through the prediction horizon.
A robust formulation could, for example, propagate bounded error tubes around the nominal trajectory, providing a robustness statement for the MPC--safety-filter interconnection.
The computation time of the current MPC implementation is well below the update period, so there is a timing margin to accommodate such extensions, as well as longer horizons, additional heating actuation, and multiple pellet types differing in size, fuel species~\cite{Lennholm2025}, or doped impurities~\cite{Lord2024}.
Adding temperature to the prediction model and observer could improve edge-density constraint evaluation, since the density limit also depends on temperature~\cite{Maris2026}.
Although model orders, tuning, and constraint definitions remain scenario and reactor specific, the hierarchical separation of pellet-rate MPC and pellet-level safety filtering could transfer to other scenarios and reactors in which density profile control must respect operational limits under pellet fuelling.

\funding{
  This work has been funded by STEP, United Kingdom, a major technology and infrastructure programme led by UK Fusion Energy (UKFE), which aims to deliver the UK's prototype fusion power plant and a path to the commercial viability of fusion.
  This publication is part of the project Balls-to-the-wall: Keeping Hydrogen Burning with Ice Bullets (project no. 19695) of the NWO Talent Programme VIDI, financed partly by the Dutch Research Council (NWO).
  DIFFER is part of the institutes organization of NWO.
}

\ack{
  The authors thank the STEP team for their support and contributions to the underlying STEP scenario and modelling infrastructure.
  During the preparation of this work, the authors used ChatGPT (OpenAI) and Claude (Anthropic) to assist with writing/reviewing the manuscript.
  The authors take full responsibility for the content of the publication.
}

\appendix
\section{Additional identification details}
\label{app:model_id_details}
This appendix collects order-selection and interpretability of the full-order model supporting the main text.

\subsection{Frequency-domain identification basics}
\label{app:frequency_domain_identification}
For any length-$N$ signal $z^k$, the normalised DFT pair used in \cref{sec:multisine_perturbation} is
\begin{equation}
    \hat z[m] = \frac{1}{N}\sum_{k=0}^{N-1} z^k \exp\!\left(-j\frac{2\pi mk}{N}\right),
\end{equation}
\begin{equation}
    z^k = \sum_{m=0}^{N-1} \hat z[m] \exp\!\left(j\frac{2\pi mk}{N}\right),
\end{equation}
where $\hat z[m]$ is the DFT coefficient at bin $m$, corresponding to physical frequency $f_m=m f_0$, and $j$ is the imaginary unit.
The local polynomial method (LPM) estimates the Fourier coefficient at each harmonic $m_i$~\cite{Pintelon2012}.

\subsection{Reduced-order basis selection}
\label{app:model_order}
\begin{figure*}[!b]
    \centering
    \begin{minipage}[t]{0.48\textwidth}
        \centering
        \includegraphics[width=\linewidth]{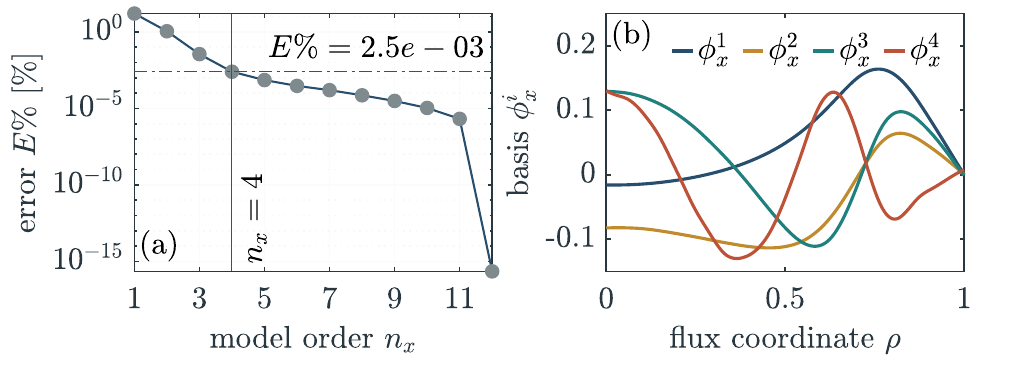}
        \caption{
            Selection of reduced-order dimension and POD basis for $\Phi_x$.
            (a) Projection error $E\%$ as a function of reduced model order $n_x$, indicating diminishing returns beyond $n_x=\paramRomNX$.
            (b) First four modes $\phi_i(\rho)$ used as columns of the projection matrix $\Phi_x$.
        }
        \label{fig:order}
    \end{minipage}
    \hfill
    \begin{minipage}[t]{0.48\textwidth}
        \centering
        \includegraphics[width=\linewidth]{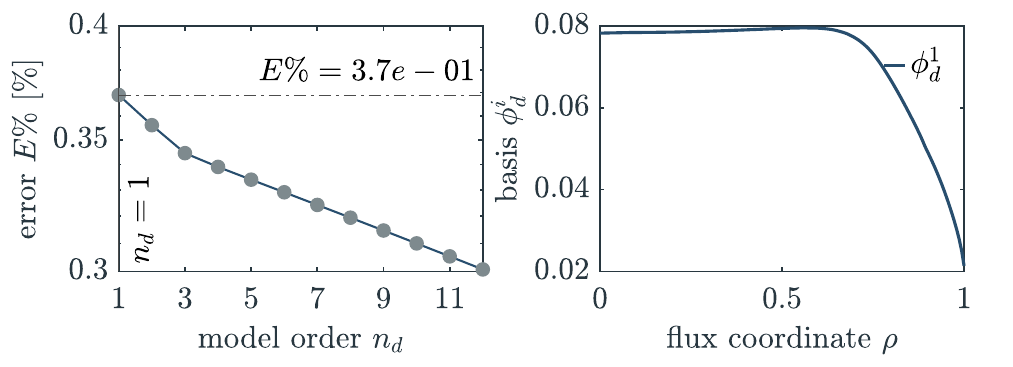}
        \caption{
            Selection of reduced-order dimension and POD basis for disturbance model $\Phi_d$.
            (a) Projection error $E\%$ as a function of reduced model order $n_d$, indicating no significant improvement beyond $n_d=1$.
            (b) The first POD mode $\phi_{d}^{1}(\rho)$ is used as the column of the projection matrix $\Phi_d$.
        }
        \label{fig:dist_order}
    \end{minipage}
\end{figure*}

From \eqref{eq:Yne_ReIm}, we select $n_x$ from the SVD of $Y_{n_e,\mathrm{ReIm}}$, quantifying retained energy via
\begin{equation}
    E\%(n_x) = 100\%\left(1-\frac{\sum_{r = 1}^{n_x}\sigma_r}{\sum_{r=1}^{n_\rho}\sigma_r}\right)^2,
\end{equation}
where $\sigma_r$ is the $r$th singular value of $Y_{n_e,\mathrm{ReIm}}$.
\Cref{fig:order}(a) shows diminishing returns beyond $n_x=\paramRomNX$; further increases primarily add noise directions to $\Phi_x$. The four orthonormal modes $\phi_x^i(\rho)$ are shown in \cref{fig:order}(b).

\subsection{Full-order model}
\label{app:red_model_id_details}
\begin{figure*}[!b]
    \centering
    \includegraphics[width=1\textwidth]{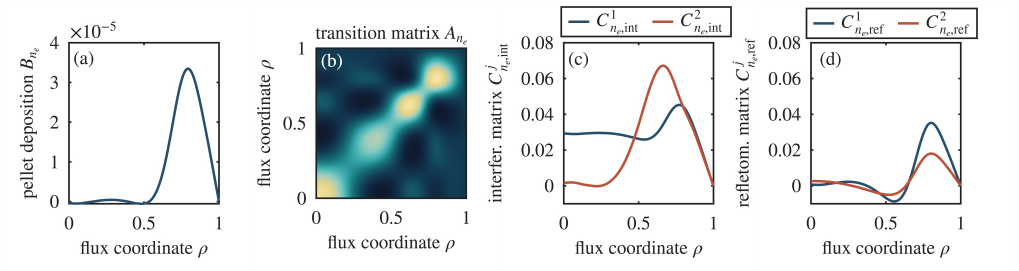}
    \caption{
        Identified full-order structure inferred from the reduced-order pellet-rate model.
        (a) Estimated input (pellet deposition) profile $B_{n_e}$.
        (b) Estimated transition matrix $A_{n_e}$ visualised over the normalised flux coordinate $\rho$.
        (c,d) Estimated interferometry and reflectometry output matrices $C^j_{n_e,\Int}$ and $C^j_{n_e,\REF}$.
    }
    \label{fig:full_sys}
\end{figure*}

We lift the reduced model to full order:
\begin{equation}
    A_{n_e} = \Phi_x A_x \Phi_x^\top,
    \quad
    B_{n_e} = \Phi_x B_x,
    \quad
    C_{n_e} = C_x \Phi_x^\top.
\end{equation}
\Cref{fig:full_sys} visualises the inferred structure.
Here the subscript $n_e$ denotes profile-coordinate lifted operators.
The pellet deposition profile $B_{n_e}$ is localised near the edge region.
The transition matrix $A_{n_e}$ exhibits dominant diagonal structure, reflecting local radial transport.
The lifted output operators $C_{n_e}$ show that the weightings in \cref{fig:sensors} are difficult to represent with the few modes.

\subsection{Disturbance basis construction}
\label{app:disturbance_basis_construction}
The disturbance basis $\Phi_d$ and output operator $C_d$ are identified from temporal snapshot matrices of noisy density profiles and measurements.
Let
\begin{equation}
    Y_{n_e} =
    \left[
    \begin{array}{cccc}
        y_{n_e}^0 & y_{n_e}^1 & \cdots & y_{n_e}^{N-1}
    \end{array}
    \right]
    \in \mathbb{R}^{n_\rho\times N},
\end{equation}
\begin{equation}
    Y =
    \left[
    \begin{array}{cccc}
        y^0 & y^1 & \cdots & y^{N-1}
    \end{array}
    \right]
    \in \mathbb{R}^{p\times N}.
    \label{eq:snapshots_Yne_Y}
\end{equation}
The perturbation measurements are obtained by removing the DC part,
\begin{equation}
    \tilde y_{n_e}^k = y_{n_e}^k - \hat y_{n_e}[0],
    \label{eq:yne_pert_allbins}
\end{equation}
and collected as
\begin{equation}
    \tilde Y_{n_e} =
    \left[
    \begin{array}{cccc}
        \tilde y_{n_e}^0 & \tilde y_{n_e}^1 & \cdots & \tilde y_{n_e}^{N-1}
    \end{array}
    \right]
    \in \mathbb{R}^{n_\rho\times N}.
    \label{eq:Yne_tilde}
\end{equation}
The disturbance basis also captures residual dynamics outside the span of $\Phi_x$.
The residuals are computed by removing the pellet-driven perturbation from the profile and diagnostic snapshots:
\begin{equation}
    \bar Y_{n_e} = Y_{n_e} - \Phi_x\Phi_x^\top \tilde Y_{n_e}
    \in \mathbb{R}^{n_\rho\times N},
\end{equation}
\begin{equation}
    \bar Y = Y - C_x\Phi_x^\top \tilde Y_{n_e}
    \in \mathbb{R}^{p\times N}.
    \label{eq:residual_snapshots}
\end{equation}
Stacking the profile and output residuals gives
\begin{equation}
    \bar R =
    \left[
    \begin{array}{c}
        \bar Y_{n_e} \\
        \bar Y
    \end{array}
    \right]\approx U_{n_d}\Sigma_{n_d}V_{n_d}^\top
    \in \mathbb{R}^{(n_\rho+p)\times N}.
    \label{eq:Rbar_def}
\end{equation}
The truncated disturbance basis and output operator are
\begin{equation}
    \left[\begin{array}{l}\Phi_d\\C_d\end{array}\right] = U_{n_d} \in\mathbb{R}^{(n_\rho+p)\times n_d}.
\end{equation}
The disturbance coefficient snapshots are
\begin{equation}
    D =
    \Sigma_{n_d}V_{n_d}^\top
    \in \mathbb{R}^{n_d\times N},
    \label{eq:disturbance_coeff_snapshots}
\end{equation}
and the nominal disturbance coefficient $\bar{d}$ is the average of the columns of $D$.

From \eqref{eq:Rbar_def}, we select $n_d$ from the SVD of $\bar R$, quantifying retained energy via
\begin{equation}
    E\%(n_d) = 100\%\left(1-\frac{\sum_{r = 1}^{n_d}\sigma_r}{\sum_{r=1}^{n_\rho}\sigma_r}\right)^2,
\end{equation}
where $\sigma_r$ is the $r$th singular value of $\bar R$.
The projection error in \cref{fig:dist_order}(a) indicates no significant improvement beyond $n_d=1$.
The first POD mode $\phi_{d}^1(\rho)$ (\cref{fig:dist_order}(b)) captures a steady-state offset across $\rho$, consistent with the steady-state density profile structure.

\section{Observer and MPC design details}
\label{app:mpc_observer_details}

\subsection{Steady-state Kalman gain and covariance tuning}
\label{app:kalman_covariance}
Let $Q=\mathrm{cov}(w^k)$ and $R=\mathrm{cov}(v^k)$ denote the process and measurement noise covariances in \eqref{eq:aug_dyn_obs} and \eqref{eq:aug_meas_obs}.
The steady-state predicted error covariance $P_\infty$ satisfies the discrete algebraic Riccati equation (DARE)
\begin{equation}
    P_\infty = A_{\mathrm{e}} P_\infty A_{\mathrm{e}}^\top + Q
    - A_{\mathrm{e}} P_\infty C_{\mathrm{e}}^\top S_\infty^{-1}
      C_{\mathrm{e}} P_\infty A_{\mathrm{e}}^\top,
    \label{eq:dare}
\end{equation}
where $S_\infty = C_{\mathrm{e}} P_\infty C_{\mathrm{e}}^\top + R$ is the innovation covariance.
The steady-state Kalman gain is
\begin{equation}
    K_\infty = P_\infty C_{\mathrm{e}}^\top S_\infty^{-1}.
    \label{eq:Kinf}
\end{equation}

The measurement covariance is set from the diagnostic noise levels in \cref{sec:sensor},
\begin{equation}
    R=\mathrm{diag}(\sigma_{\Int}^2,\sigma_{\Int}^2,\sigma_{\REF}^2,\sigma_{\REF}^2)\in\mathbb{R}^{p\times p}.
\end{equation}
The process noise covariance is block-diagonal,
\begin{equation}
    Q =
    \mathrm{blkdiag}(Q_x,Q_d)\in\mathbb{R}^{(n_x+n_d)\times(n_x+n_d)},
    \label{eq:Q_def}
\end{equation}
with $Q_x\in\mathbb{R}^{n_x\times n_x}$ penalising unmodelled dynamics in the perturbation subspace and $Q_d = \sigma_{w,d}^2 I_{n_d}$ penalising drift of the steady-state disturbance.
Both blocks are estimated from the multisine identification dataset using one-step prediction residuals.
For $Q_x$, projecting the noisy identification profiles gives state snapshots $x^k = \Phi_x^\top \tilde y_{n_e}^k$, where $\tilde y_{n_e}^k = y_{n_e}^k - \bar y_{n_e}$ is the centred density profile from \cref{sec:identification}, from which the residuals
\begin{equation}
    \hat w^k = x^{k+1} - A_x x^k - B_\delta \tilde\delta^k
    \label{eq:proc_noise_residual}
\end{equation}
quantify the unmodelled dynamics in each mode.
Diagonal entries $\sigma_{w,i}^2 = [Q_x]_{ii}$ are set to the sample variances,
\begin{equation}
    Q_x = \mathrm{diag}\!\left(\mathrm{var}(\hat w_1^k),\ldots,\mathrm{var}(\hat w_{n_x}^k)\right).
    \label{eq:Qx_est}
\end{equation}
An identical procedure is applied for $Q_d$: the disturbance coefficient snapshots $d^k$ from \cref{app:disturbance_basis_construction} are modelled as following the random walk $d^{k+1} = d^k + w_d^k$, so the residuals are the differences $\hat w_d^k = d^{k+1} - d^k$ and $\sigma_{w,d}^2 = \mathrm{var}(\hat w_d^k)$.
All standard deviations are collected in \cref{tab:noise_params}.

\begin{table}[!b]
    \caption{
        Noise standard deviations ($\times10^{-3}$) for the Kalman filter covariances $Q$ and $R$.
    }
    \label{tab:noise_params}
    \centering
    \small
    \begin{tabular}{lccccccc}
        \toprule
        & $\sigma_{\Int}$ & $\sigma_{\REF}$ & $\sigma_{w,1}$ & $\sigma_{w,2}$ & $\sigma_{w,3}$ & $\sigma_{w,4}$ & $\sigma_{w,d}$ \\
        \midrule
        Value & $20.0$ & $5.00$ & $32.7$ & $7.64$ & $1.15$ & $2.71$ & $8.76$ \\
        \bottomrule
    \end{tabular}
\end{table}

\subsection{Constraint tightening for disturbance offsets}
\label{app:constraint_tightening}
The terminal set uses a time-invariant state constraint, while the online edge-density constraint in \eqref{eq:edge_constraint_pred} depends on the current disturbance estimate $\hat d^{k|k}$.
We assume $\hat d^{k|k}$ remains in the bounded set
\begin{equation}
    \mathcal{D} = \{d\in\mathbb{R}^{n_d} : (1-\eta_d)\bar d\leq d\leq (1+\eta_d)\bar d \},
\end{equation}
where $\bar d$ is the nominal disturbance from \cref{sec:phid_cd}.
The factor $\eta_d=\paramControllerEtaD$ is small, consistent with the accurate model; more uncertainty warrants a larger set.
The tightened admissible set is chosen so that it satisfies the edge-density constraint for every $d\in\mathcal{D}$:
\begin{equation}
    \bar{\mathcal{X}}_e =
    \left\{ x : a_x^\top x \leq \bar h_x \right\},
    \quad
    \bar h_x := n_e^{\mathrm{lim}} - \max_{d \in \mathcal{D}} a_d^\top d.
    \label{eq:Xbar_def}
\end{equation}

\subsection{Extended invariant terminal set}
\label{app:terminal_set}
This appendix details the terminal set $\mathcal{Z}_f$ used in the artificial reference tracking MPC
formulation in \cref{sec:rt_mpc}.
Without a terminal constraint, the finite prediction horizon provides no guarantee that a feasible solution exists at the next iteration; the terminal set $\mathcal{Z}_f$ and its associated feedback law prevent the predicted trajectory from reaching an infeasible state.

To derive the extended invariant terminal set, we use the error variables of \eqref{eq:error_vars} and the prediction model of \eqref{eq:mpc_lifted_model}, which yields the error dynamics
\begin{equation}
    e_x^{i+1} = A_{\mathrm{c}} e_x^i + B_{\mathrm{c}} e_u^i.
    \label{eq:app_error_dyn}
\end{equation}
and we introduce the extended coordinate
\begin{equation}
    \zeta^{i|k} =
    \left[\begin{array}{c}
        e_x^{i|k} \\ x_a \\ u_a
    \end{array}\right]\in\mathbb{R}^{2 n_x + 1}.
\end{equation}

Next we aim to construct a terminal set $\mathcal{Z}_f$ for the terminal extended coordinate $\zeta^{N_c|k}$ such that once $\zeta^{N_c|k}$ enters $\mathcal{Z}_f$ the MPC remains stable and recursively feasible under the terminal control law $e_u = K_{\mathrm{c}} e_x$.

The terminal control law $K_{\mathrm{c}}$ is the unconstrained optimal solution to the infinite-horizon linear quadratic regulator (LQR) problem, which is computed offline by solving the discrete-time algebraic Riccati equation:
\begin{equation}
    P_{\mathrm{c}} = A_{\mathrm{c}}^\top P_{\mathrm{c}} A_{\mathrm{c}} - A_{\mathrm{c}}^\top P_{\mathrm{c}} B_{\mathrm{c}} T_\mathrm{c}^{-1} B_{\mathrm{c}}^\top P_{\mathrm{c}} A_{\mathrm{c}} + Q_{\mathrm{c}},
\end{equation}
\begin{equation}
    K_{\mathrm{c}} = -T_{\mathrm{c}}^{-1} B_{\mathrm{c}}^\top P_{\mathrm{c}} A_{\mathrm{c}},\quad T_\mathrm{c} = (R_{\mathrm{c}} + B_{\mathrm{c}}^\top P_{\mathrm{c}} B_{\mathrm{c}}).
\end{equation}
Under this control law, the closed-loop dynamics are
\begin{equation}
    e_x^{i+1} = A_K e_x^i, \quad A_K = A_{\mathrm{c}} + B_{\mathrm{c}} K_{\mathrm{c}}.
    \label{eq:app_closed_loop_dyn}
\end{equation}

First we define the set of admissible terminal coordinates $\mathcal{Z}$ by imposing the following constraints:
\begin{equation}
    \left\{\begin{array}{l}
        (x_a,u_a) \in \bar{\mathcal{X}}_e \times \mathcal{U}, \\
        x_a + e_x \in \bar{\mathcal{X}}_e, \\
        u_a + K_{\mathrm{c}}e_x \in \mathcal{U}, \\
    \end{array}\right.
    \label{eq:app_Zf_conditions1}
\end{equation}
The first two conditions require the artificial steady state itself to be admissible.
The third ensures the actual terminal state $x = x_a + e_x$ satisfies the edge-density limit, and the fourth ensures the input $u_a + K_{\mathrm{c}} e_x$ under the terminal control law respects the input bounds.

Next, for recursive feasibility we require that the terminal stabilising control law $K_{\mathrm{c}}$ renders the terminal coordinate $\zeta$ invariant under the closed-loop dynamics in \eqref{eq:app_closed_loop_dyn},
which requires
\begin{equation}
    \mathrm{blkdiag}(A_\mathrm{K},\,I_n,\,I_m)\mathcal{Z}_f \subseteq \mathcal{Z}_f \subseteq \mathcal{Z}.
\end{equation}
The terminal invariant set $\mathcal{Z}_f$ is then constructed as the maximal invariant subset of $\mathcal{Z}$ under the closed-loop dynamics and is computed offline using MPT3~\cite{Herceg2013}.

\bibliographystyle{bib_style}
\bibliography{tex/references}

@article{Baker2024,
   author = {Adam Baker},
   doi = {10.1098/rsta.2023.0401},
   issn = {1364-503X},
   issue = {2280},
   journal = {Philosophical Transactions of the Royal Society A: Mathematical, Physical and Engineering Sciences},
   month = {10},
   publisher = {Royal Society Publishing},
   title = {The Spherical Tokamak for Energy Production (STEP) in context: UK public sector approach to fusion energy},
   volume = {382},
   url = {http://royalsocietypublishing.org/rsta/article/112622},
   year = {2024}
}

@article{Peng1985,
   author = {Y-K. M. Peng and D. J. Strickler and S. K. Borowski and W. R. Hamilton and R. L. Reid and J. R. Haines and V. D. Lee and G. E. Gorker and S. S. Kalsi and B. W. Riemer and E. C. Selcow and G. R. Dalton and G. T. Bussell and J. B. Miller},
   doi = {10.13182/FST85-A40067},
   issn = {0748-1896},
   issue = {1P2A},
   journal = {Fusion Technology},
   month = {7},
   pages = {338-343},
   publisher = {Taylor \& Francis},
   title = {Spherical Torus: An Approach to Compact Fusion at Low Field - Initial Ignition Assessments},
   volume = {8},
   url = {https://www.tandfonline.com/doi/full/10.13182/FST85-A40067},
   year = {1985}
}

@article{Waldon2024,
   author = {Chris Waldon and Stuart I. Muldrew and Jonathan Keep and Roel Verhoeven and Terry Thompson and Mark Kisbey-Ascott},
   doi = {10.1098/rsta.2023.0414},
   issn = {1364-503X},
   issue = {2280},
   journal = {Philosophical Transactions of the Royal Society A: Mathematical, Physical and Engineering Sciences},
   month = {10},
   publisher = {Royal Society Publishing},
   title = {Concept design overview: a question of choices and compromise},
   volume = {382},
   url = {http://royalsocietypublishing.org/rsta/article/112648},
   year = {2024}
}

@article{Meyer2024,
   author = {Hendrik Meyer},
   doi = {10.1098/rsta.2023.0406},
   issn = {1364-503X},
   issue = {2280},
   journal = {Philosophical Transactions of the Royal Society A: Mathematical, Physical and Engineering Sciences},
   month = {10},
   publisher = {Royal Society Publishing},
   title = {Plasma burn—mind the gap},
   volume = {382},
   url = {http://royalsocietypublishing.org/rsta/article/112674},
   year = {2024}
}

@article{Lux2024,
   author = {Hanni Lux and Chris Brown and Matthew Butcher and Rhian Chapman and Jack Foster and Nousheen Nawal},
   doi = {10.1098/rsta.2023.0413},
   issn = {1364-503X},
   issue = {2280},
   journal = {Philosophical Transactions of the Royal Society A: Mathematical, Physical and Engineering Sciences},
   month = {10},
   pages = {7635-7642},
   publisher = {Institute of Electrical and Electronics Engineers Inc.},
   title = {Optimizing the cost of the STEP programme},
   volume = {382},
   url = {http://royalsocietypublishing.org/rsta/article/112642},
   year = {2024}
}

@article{Lennholm2024a,
   author = {M. Lennholm and S. Aleiferis and S. Bakes and O.P. Bardsley and M. van Berkel and F.J. Casson and F. Chaudry and N.J. Conway and T.C. Hender and S.S. Henderson and A. Hudoba and B. Kool and M. Lafferty and H. Meyer and J. Mitchell and A. Mitra and R. Osawa and R. Otin and A. Parrott and T. Thompson and G. Xia},
   doi = {10.1088/1741-4326/ad6012},
   issn = {0029-5515},
   issue = {9},
   journal = {Nuclear Fusion},
   month = {9},
   pages = {096036},
   publisher = {IOP Publishing},
   title = {Plasma control for the step prototype power plant},
   volume = {64},
   url = {https://iopscience.iop.org/article/10.1088/1741-4326/ad6012},
   year = {2024}
}

@article{Lennholm2024b,
   author = {M. Lennholm and S. Aleiferis and S. Bakes and O. P. Bardsley and M. van Berkel and F. J. Casson and F. Chaudry and N. J. Conway and T. C. Hender and S. S. Henderson and B. Kool and M. Lafferty and H. F. Meyer and J. Mitchell and A. Mitra and R. Osawa and R. Otin and A. Parrot and T. Thompson and G. Xia and the STEP Team},
   doi = {10.1098/rsta.2023.0403},
   issn = {1364-503X},
   issue = {2280},
   journal = {Philosophical Transactions of the Royal Society A: Mathematical, Physical and Engineering Sciences},
   month = {10},
   publisher = {The Royal Society},
   title = {Controlling a new plasma regime},
   volume = {382},
   url = {http://royalsocietypublishing.org/rsta/article/112693},
   year = {2024}
}

@article{Kool2026,
   author = {B. Kool and M. Lennholm and A. Parrott and P.A. Figueiredo and G.L. Derks and O.P. Bardsley and M. Lord and A. Cureton and S.S. Henderson and N.J. Conway and J. Lovell and T.A. Wijkamp and N. Lonigro and S.P. Kobussen and L. Ceelen and K. Verhaegh and M. van Berkel},
   doi = {10.1016/j.fusengdes.2025.115602},
   issn = {09203796},
   journal = {Fusion Engineering and Design},
   month = {3},
   pages = {115602},
   publisher = {North-Holland},
   title = {From MAST-U to STEP: Power exhaust control challenges and opportunities},
   volume = {224},
   url = {https://linkinghub.elsevier.com/retrieve/pii/S0920379625007975},
   year = {2026}
}

@article{Lennholm2025,
   author = {M. Lennholm and L. Piron and D. Valcarcel and P. Almond and M. Baruzzo and M. van Berkel and T. Bosman and L. Ceelen and P. Fox and K. Kirov and B. Kool and C. Lowry and J. Mitchell and B. Sieglin and H. Sun},
   doi = {10.1103/PRXEnergy.4.023007},
   issn = {2768-5608},
   issue = {2},
   journal = {PRX Energy},
   month = {5},
   pages = {023007},
   publisher = {American Physical Society},
   title = {Fusion Burn Regulation via Deuterium Tritium Mixture Control in the Joint European Torus},
   volume = {4},
   url = {https://link.aps.org/doi/10.1103/PRXEnergy.4.023007},
   year = {2025}
}

@article{Lord2024,
   author = {Michael Lord and Iryna Bennett and Chris Harrington and Adam Cooper and Dan Lee-Lane and Adam Cureton and Cameron Olde and Megan Thompson and Dinusha Jayasundara and Toby Meatyard},
   doi = {10.1098/rsta.2023.0410},
   issn = {1364-503X},
   issue = {2280},
   journal = {Philosophical Transactions of the Royal Society A: Mathematical, Physical and Engineering Sciences},
   month = {10},
   title = {Fusing together an outline design for sustained fuelling and tritium self-sufficiency},
   volume = {382},
   url = {http://royalsocietypublishing.org/rsta/article/112644},
   year = {2024}
}

@article{Peeters2000,
   author = {A G Peeters},
   doi = {10.1088/0741-3335/42/12B/318},
   issn = {0741-3335},
   issue = {12B},
   journal = {Plasma Physics and Controlled Fusion},
   month = {12},
   pages = {B231-B242},
   publisher = {IOP Publishing},
   title = {The bootstrap current and its consequences},
   volume = {42},
   url = {https://iopscience.iop.org/article/10.1088/0741-3335/42/12B/318},
   year = {2000}
}

@article{Biswas2025,
   author = {Bodhi Biswas and Simon Freethy and Roddy Vann},
   doi = {10.1088/1741-4326/ad8fbc},
   issn = {0029-5515},
   issue = {1},
   journal = {Nuclear Fusion},
   month = {1},
   pages = {016010},
   publisher = {IOP Publishing},
   title = {Fully-relativistic electron Bernstein wave current drive simulations in the STEP spherical tokamak},
   volume = {65},
   url = {https://iopscience.iop.org/article/10.1088/1741-4326/ad8fbc},
   year = {2025}
}

@article{Angioni2014,
   author = {C Angioni and P Helander},
   doi = {10.1088/0741-3335/56/12/124001},
   issn = {0741-3335},
   issue = {12},
   journal = {Plasma Physics and Controlled Fusion},
   month = {12},
   pages = {124001},
   publisher = {IOP Publishing},
   title = {Neoclassical transport of heavy impurities with poloidally asymmetric density distribution in tokamaks},
   volume = {56},
   url = {https://iopscience.iop.org/article/10.1088/0741-3335/56/12/124001},
   year = {2014}
}

@article{Giacomin2022,
   author = {M. Giacomin and A. Pau and P. Ricci and O. Sauter and T. Eich and the ASDEX Upgrade team and JET Contributors and the TCV team},
   doi = {10.1103/PhysRevLett.128.185003},
   issn = {0031-9007},
   issue = {18},
   journal = {Physical Review Letters},
   month = {5},
   pages = {185003},
   publisher = {American Physical Society},
   title = {First-Principles Density Limit Scaling in Tokamaks Based on Edge Turbulent Transport and Implications for ITER},
   volume = {128},
   url = {https://link.aps.org/doi/10.1103/PhysRevLett.128.185003},
   year = {2022}
}

@inproceedings{Bosman2022,
   author = {T. Bosman and M. van Berkel and M. de Baar},
   doi = {10.1109/CCTA49430.2022.9966088},
   isbn = {978-1-6654-7338-5},
   booktitle = {2022 IEEE Conference on Control Technology and Applications (CCTA)},
   month = {8},
   pages = {812-818},
   publisher = {IEEE},
   title = {Constrained model-predictive control of the electron density profile in ITER using two pellet injectors},
   url = {https://ieeexplore.ieee.org/document/9966088/},
   year = {2022}
}

@article{Bosman2023,
   author = {T.O.S.J. Bosman and F. Koechl and A. Ho and M.R. de Baar and D. Krishnamoorthy and M. van Berkel},
   doi = {10.1088/1741-4326/ad0251},
   issn = {0029-5515},
   issue = {12},
   journal = {Nuclear Fusion},
   month = {12},
   pages = {126047},
   publisher = {IOP Publishing},
   title = {Integrated model control simulations of the electron density profile and the implications of using multiple discrete pellet injectors for control},
   volume = {63},
   url = {https://iopscience.iop.org/article/10.1088/1741-4326/ad0251},
   year = {2023}
}

@article{Orrico2023,
   author = {Christopher A. Orrico and Matthijs van Berkel and Thomas O. S. J. Bosman and W. P. M. H. Heemels and Dinesh Krishnamoorthy},
   doi = {10.1109/LCSYS.2023.3282891},
   issn = {2475-1456},
   journal = {IEEE Control Systems Letters},
   pages = {1897-1902},
   publisher = {Institute of Electrical and Electronics Engineers Inc.},
   title = {Mixed-Integer MPC Strategies for Fueling and Density Control in Fusion Tokamaks},
   volume = {7},
   url = {https://ieeexplore.ieee.org/document/10143972/},
   year = {2023}
}

@book{Kirches2011,
   author = {Christian Kirches},
   city = {Wiesbaden},
   doi = {10.1007/978-3-8348-8202-8},
   isbn = {978-3-8348-1572-9},
   journal = {Fast Numerical Methods for Mixed-Integer Nonlinear Model-Predictive Control},
   publisher = {Vieweg+Teubner Verlag},
   title = {Fast Numerical Methods for Mixed-Integer Nonlinear Model-Predictive Control},
   url = {http://link.springer.com/10.1007/978-3-8348-8202-8},
   year = {2011}
}

@article{Orrico2025,
   author = {C.A. Orrico and M. van Berkel and T.O.S.J. Bosman and L. Ceelen and W.P.M.H. Heemels and F. Koechl and D. Krishnamoorthy},
   doi = {10.1088/1741-4326/ade54e},
   issn = {0029-5515},
   issue = {7},
   journal = {Nuclear Fusion},
   month = {7},
   pages = {076041},
   publisher = {IOP Publishing},
   title = {Predictive density profile control with discrete pellets, applied to integrated simulations of ITER},
   volume = {65},
   url = {https://iopscience.iop.org/article/10.1088/1741-4326/ade54e},
   year = {2025}
}

@article{Romanelli2014,
   author = {Michele Romanelli and Gerard Corrigan and Vassili Parail and Sven Wiesen and Roberto Ambrosino and Paula da Silva Aresta Belo and Luca Garzotti and Derek Harting and Florian K{\"o}chl and Tuomas Koskela and Laura Lauro-Taroni and Chiara Marchetto and Massimiliano Mattei and Elina Militello-Asp and Maria Filomena Ferreira Nave and Stanislas Pamela and Antti Salmi and P{\"a}r Strand and Gabor Szepesi},
   doi = {10.1585/pfr.9.3403023},
   issn = {1880-6821},
   issue = {0},
   journal = {Plasma and Fusion Research},
   month = {4},
   pages = {3403023-3403023},
   publisher = {The Japan Society of Plasma Science and Nuclear Fusion Research},
   title = {JINTRAC: A System of Codes for Integrated Simulation of Tokamak Scenarios},
   volume = {9},
   url = {https://www.jstage.jst.go.jp/article/pfr/9/0/9_3403023/_article},
   year = {2014}
}

@report{Koechl2012,
  author      = {K{\"o}chl, Florian and P{\'e}gouri{\'e}, B. and Matsuyama, A. and Nehme, H. and Waller, V. and Frigione, D. and Garzotti, L. and Kamelander, G. and Parail, V. and {{JET EFDA Contributors}}},
  title       = {Modelling of Pellet Particle Ablation and Deposition: The Hydrogen Pellet Injection Code {HPI2}},
  type        = {Preprint},
  institution = {JET-EFDA},
  number      = {EFDA-JET-PR(12)57},
  location    = {Culham, UK},
  pages       = {1--82},
  year        = {2012},
  url         = {https://scipub.euro-fusion.org/archives/jet-archive/modelling-of-pellet-particle-ablation-and-deposition-the-hydrogen-pellet-injection-code-hpi2}
}

@book{Pintelon2012,
   author = {Rik Pintelon and Johan Schoukens},
   doi = {10.1002/9781118287422},
   edition = {Second},
   isbn = {9780470640371},
   month = {3},
   publisher = {Wiley},
   title = {System Identification: a frequency domain approach},
   url = {https://onlinelibrary.wiley.com/doi/book/10.1002/9781118287422},
   year = {2012}
}

@article{vanBerkel2026,
   author = {M. van Berkel and G.L. Derks and L. Ceelen and T.O.S.J. Bosman and B. Kool and T. Ravensbergen and J.T.W. Koenders and C. Orrico and L.L.T.C. Jansen and J.J. Palacios Roman and A. Perek and H. Anand and M.R. de Baar and M. Bernert and D. Brida and I.S. Carvalho and B.P. Duval and D. Eldon and N. Fedorczak and O. Février and C. Galperti and S.S. Henderson and R.J.R. van Kampen and D. King and K. Kirov and O. Kudlacek and M. Lennholm and A. Leonard and N. Lonigro and J. Lovell and R. Nouailletas and A. Parrott and L. Piron and H. Reimerdes and B. Sieglin and J. Slief and H. Sun and T. Tala and C. Theiler and D. Valcarcel and K. Verhaegh and C. Vincent and D. Weldon and E. Westerhof and T.A. Wijkamp and S. Wiesen},
   doi = {10.1088/1741-4326/ae30f1},
   issn = {0029-5515},
   issue = {3},
   journal = {Nuclear Fusion},
   month = {3},
   pages = {036017},
   publisher = {IOP Publishing},
   title = {Systematic multi-machine analysis of the exhaust time-dependent behavior in tokamaks},
   volume = {66},
   url = {https://iopscience.iop.org/article/10.1088/1741-4326/ae30f1},
   year = {2026}
}

@article{Derks2026,
   author = {G.L. Derks and J.T.W. Koenders and H. Yang and H. Reimerdes and O. Février and S. Kobussen and B. Kool and E.M.M. Kivits and A. Perek and C. Theiler and T. Wijkamp and M. van Berkel and E. Westerhof and S. Wiesen},
   doi = {10.1088/1741-4326/ae5cb2},
   issn = {0029-5515},
   issue = {6},
   journal = {Nuclear Fusion},
   month = {6},
   pages = {066010},
   title = {A multi-model system-identification comparison with the global particle dynamics in TCV},
   volume = {66},
   url = {https://iopscience.iop.org/article/10.1088/1741-4326/ae5cb2},
   year = {2026}
}

@article{Biel2015,
   author = {Wolfgang Biel and Marco de Baar and Andreas Dinklage and Federico Felici and Ralf König and Hans Meister and Wolfgang Treutterer and Ronald Wenninger},
   doi = {10.1016/j.fusengdes.2015.01.046},
   issn = {09203796},
   journal = {Fusion Engineering and Design},
   month = {10},
   pages = {8-15},
   publisher = {North-Holland},
   title = {DEMO diagnostics and burn control},
   volume = {96-97},
   url = {https://linkinghub.elsevier.com/retrieve/pii/S0920379615000733},
   year = {2015}
}

@article{Blanken2018,
   author = {T.C. Blanken and F. Felici and C.J. Rapson and M.R. de Baar and W.P.M.H. Heemels},
   doi = {10.1016/j.fusengdes.2017.11.006},
   issn = {09203796},
   journal = {Fusion Engineering and Design},
   month = {1},
   pages = {87-103},
   publisher = {North-Holland},
   title = {Control-oriented modeling of the plasma particle density in tokamaks and application to real-time density profile reconstruction},
   volume = {126},
   url = {https://linkinghub.elsevier.com/retrieve/pii/S0920379617309031},
   year = {2018}
}

@article{Proctor2016,
   author = {Joshua L. Proctor and Steven L. Brunton and J. Nathan Kutz},
   doi = {10.1137/15M1013857},
   issn = {1536-0040},
   issue = {1},
   journal = {SIAM Journal on Applied Dynamical Systems},
   month = {1},
   pages = {142-161},
   publisher = {Society for Industrial and Applied Mathematics Publications},
   title = {Dynamic Mode Decomposition with Control},
   volume = {15},
   url = {https://epubs.siam.org/doi/10.1137/15M1013857},
   year = {2016}
}

@inproceedings{Krupa2024,
   author = {P. Krupa and J. Köhler and A. Ferramosca and I. Alvarado and M.N. Zeilinger and T. Alamo and D. Limon},
   doi = {10.1109/CDC56724.2024.10886854},
   isbn = {979-8-3503-1633-9},
   booktitle = {2024 IEEE 63rd Conference on Decision and Control (CDC)},
   month = {12},
   pages = {2977-2991},
   publisher = {IEEE},
   title = {Model predictive control for tracking using artificial references: Fundamentals, recent results and practical implementation},
   url = {https://ieeexplore.ieee.org/document/10886854/},
   year = {2024}
}

@article{Tholerus2024,
   author = {E. Tholerus and F.J. Casson and S.P. Marsden and T. Wilson and D. Brunetti and P. Fox and S.J. Freethy and T.C. Hender and S.S. Henderson and A. Hudoba and K.K. Kirov and F. Koechl and H. Meyer and S.I. Muldrew and C. Olde and B.S. Patel and C.M. Roach and S. Saarelma and G. Xia},
   doi = {10.1088/1741-4326/ad6ea2},
   issn = {0029-5515},
   issue = {10},
   journal = {Nuclear Fusion},
   month = {10},
   pages = {106030},
   publisher = {IOP Publishing},
   title = {Flat-top plasma operational space of the STEP power plant},
   volume = {64},
   url = {https://iopscience.iop.org/article/10.1088/1741-4326/ad6ea2},
   year = {2024}
}

@InProceedings{Veen2020,
   author = {Veen, Lourens E. and Hoekstra, Alfons G.},
   editor = {Krzhizhanovskaya, Valeria V. and Z{\'a}vodszky, G{\'a}bor and Lees, Michael H. and Dongarra, Jack J. and Sloot, Peter M. A. and Brissos, S{\'e}rgio and Teixeira, Jo{\~a}o},
   title = {Easing Multiscale Model Design and Coupling with MUSCLE 3},
   booktitle = {Computational Science -- ICCS 2020},
   year = {2020},
   publisher = {Springer International Publishing},
   address = {Cham},
   pages = {425--438},
   isbn = {978-3-030-50433-5}
}

@article{Carrard2025,
   author = {Maylis Carrard and R Sabot and Y Moudden and F Clairet and C Jammes and C Bouchand and C Bottereau},
   doi = {10.1088/1361-6587/ade62b},
   issn = {0741-3335},
   issue = {7},
   journal = {Plasma Physics and Controlled Fusion},
   month = {7},
   pages = {075018},
   publisher = {IOP Publishing},
   title = {Implementation of real-time reflectometry for electronic density profile reconstruction on the WEST tokamak},
   volume = {67},
   url = {https://iopscience.iop.org/article/10.1088/1361-6587/ade62b},
   year = {2025}
}

@article{Valovic2019,
   author = {M. Valovič and Y. Baranov and A. Boboc and J. Buchanan and J. Citrin and E. Delabie and L. Frassinetti and J.M. Fontdecaba and L. Garzotti and C. Giroud and R. McKean and E. Lerche and V. Kiptily and F. Köchl and M. Marin and M. Maslov and S. Menmuir and G. Tvalashvili and H. Weisen},
   doi = {10.1088/1741-4326/ab3812},
   issn = {0029-5515},
   issue = {10},
   journal = {Nuclear Fusion},
   month = {10},
   pages = {106047},
   publisher = {IOP Publishing},
   title = {Control of the hydrogen:deuterium isotope mixture using pellets in JET},
   volume = {59},
   url = {https://iopscience.iop.org/article/10.1088/1741-4326/ab3812},
   year = {2019}
}

@article{Marin2021,
   author = {M. Marin and J. Citrin and L. Garzotti and M. Valovic and C. Bourdelle and Y. Camenen and F.J. Casson and A. Ho and F. Koechl and M. Maslov and JET Contributors},
   doi = {10.1088/1741-4326/abda00},
   issn = {0029-5515},
   issue = {3},
   journal = {Nuclear Fusion},
   month = {3},
   pages = {036042},
   publisher = {IOP Publishing},
   title = {Multiple-isotope pellet cycles captured by turbulent transport modelling in the JET tokamak},
   volume = {61},
   url = {https://iopscience.iop.org/article/10.1088/1741-4326/abda00},
   year = {2021}
}

@article{Alvarez2026,
   author = {A. Panera Alvarez and F. Koechl and J. Artaud and E. Geulin and B. Pégourié and E. Vergnaud and C. Bourdelle and S. Wiesen},
   doi = {10.1088/1741-4326/ae89cd},
   issn = {0029-5515},
   issue = {9},
   journal = {Nuclear Fusion},
   month = {9},
   pages = {096009},
   publisher = {IOP Publishing},
   title = {Integrated full pulse modeling for pellet injection in tokamaks: HPI2 model improvement and validation in WEST},
   volume = {66},
   url = {https://iopscience.iop.org/article/10.1088/1741-4326/ae89cd},
   year = {2026}
}

@article{Chatterjee2000,
   author = {Chatterjee, Anindya},
   issn = {0011-3891},
   journal = {Current Science},
   title = {An Introduction to the Proper Orthogonal Decomposition},
   volume = {78},
   number = {7},
   pages = {808--817},
   url = {https://www.jstor.org/stable/24103957},
   year = {2000}
}

@article{Morato2020,
   author = {Marcelo M. Morato and Julio E. Normey-Rico and Olivier Sename},
   doi = {10.1016/j.arcontrol.2020.04.016},
   issn = {13675788},
   journal = {Annual Reviews in Control},
   month = {1},
   pages = {64-80},
   publisher = {Pergamon},
   title = {Model predictive control design for linear parameter varying systems: A survey},
   volume = {49},
   url = {https://linkinghub.elsevier.com/retrieve/pii/S1367578820300250},
   year = {2020}
}

@article{Mayne2016,
   author = {David Mayne},
   doi = {10.1016/j.arcontrol.2016.04.006},
   issn = {13675788},
   journal = {Annual Reviews in Control},
   month = {1},
   pages = {184-192},
   publisher = {Pergamon},
   title = {Robust and stochastic model predictive control: Are we going in the right direction?},
   volume = {41},
   url = {https://linkinghub.elsevier.com/retrieve/pii/S1367578816300098},
   year = {2016}
}

@article{Maeder2009,
   author = {Urban Maeder and Francesco Borrelli and Manfred Morari},
   doi = {10.1016/j.automatica.2009.06.005},
   issn = {00051098},
   issue = {10},
   journal = {Automatica},
   month = {10},
   pages = {2214-2222},
   publisher = {Pergamon},
   title = {Linear offset-free Model Predictive Control},
   volume = {45},
   url = {https://linkinghub.elsevier.com/retrieve/pii/S0005109809002969},
   year = {2009}
}

@article{vanBerkel2020,
   author = {M van Berkel and R J R van Kampen and G Vandersteen and T Kobayashi and T Ravensbergen and H Igami and J T Lammers and G W Oosterwegel and C Galperti and F Felici and M R de Baar},
   doi = {10.1088/1361-6587/ab9eaa},
   issn = {0741-3335},
   issue = {9},
   journal = {Plasma Physics and Controlled Fusion},
   month = {9},
   pages = {094001},
   publisher = {IOP Publishing},
   title = {Correcting for non-periodic behaviour in perturbative experiments: application to heat pulse propagation and modulated gas-puff experiments},
   volume = {62},
   url = {https://iopscience.iop.org/article/10.1088/1361-6587/ab9eaa},
   year = {2020}
}

@inbook{Hespanha2002,
   author = {João P. Hespanha},
   doi = {10.7551/mitpress/1250.003.0012},
   booktitle = {Analog VLSI},
   month = {9},
   pages = {231-250},
   publisher = {The MIT Press},
   title = {Linear Systems Theory},
   url = {https://direct.mit.edu/books/book/1826/chapter/50713/Linear-Systems-Theory},
   year = {2002}
}

@book{Simon2006,
   author = {Dan Simon},
   doi = {10.1002/0470045345},
   isbn = {9780471708582},
   journal = {Optimal State Estimation: Kalman, H∞, and Nonlinear Approaches},
   month = {5},
   pages = {1-526},
   publisher = {Wiley},
   title = {Optimal State Estimation},
   url = {https://onlinelibrary.wiley.com/doi/book/10.1002/0470045345},
   year = {2006}
}

@article{Andersson2019,
   author = {Joel A. E. Andersson and Joris Gillis and Greg Horn and James B. Rawlings and Moritz Diehl},
   doi = {10.1007/s12532-018-0139-4},
   issn = {1867-2949},
   issue = {1},
   journal = {Mathematical Programming Computation},
   month = {3},
   pages = {1-36},
   publisher = {Springer},
   title = {CasADi: a software framework for nonlinear optimization and optimal control},
   volume = {11},
   url = {http://link.springer.com/10.1007/s12532-018-0139-4},
   year = {2019}
}

@article{Stellato2020,
   author = {Bartolomeo Stellato and Goran Banjac and Paul Goulart and Alberto Bemporad and Stephen Boyd},
   doi = {10.1007/s12532-020-00179-2},
   issn = {1867-2949},
   issue = {4},
   journal = {Mathematical Programming Computation},
   month = {12},
   pages = {637-672},
   publisher = {Springer},
   title = {OSQP: an operator splitting solver for quadratic programs},
   volume = {12},
   url = {http://link.springer.com/10.1007/s12532-020-00179-2},
   year = {2020}
}

@article{vanKampen2023,
   author = {Ricky J. R. van Kampen and Matthijs van Berkel and Hans Zwart},
   doi = {10.1109/LCSYS.2022.3186626},
   issn = {2475-1456},
   journal = {IEEE Control Systems Letters},
   pages = {247-252},
   publisher = {Institute of Electrical and Electronics Engineers Inc.},
   title = {Estimating Space-Dependent Coefficients for 1D Transport Using Gaussian Processes as State Estimator in the Frequency Domain},
   volume = {7},
   url = {https://ieeexplore.ieee.org/document/9807334/},
   year = {2023}
}

@article{Ploeckl2025,
   author = {B. Ploeckl and M. Cavinato and N. Hajnal and M. Kircher and P.T. Lang and S. Nakamura and G. Phillips and J. Tretter and S. Yamamoto},
   doi = {10.1016/j.fusengdes.2025.114829},
   issn = {09203796},
   journal = {Fusion Engineering and Design},
   month = {3},
   pages = {114829},
   publisher = {North-Holland},
   title = {Status of the Pellet Launching System for JT-60SA and its importance for EU-DEMO},
   volume = {212},
   url = {https://linkinghub.elsevier.com/retrieve/pii/S092037962500033X},
   year = {2025}
}

@article{Lang2026,
   author = {Peter Lang and Alexander Bock and Rainer Fischer and Florian Gschoesser and Sean Hayes and Ondrej Kudlacek and Bernhard Ploeckl and Bernhard Sieglin and Gerald Sellmair and Wolfgang Treutterer and ASDEX Upgrade Team},
   doi = {10.1080/15361055.2026.2629150},
   issn = {1536-1055},
   journal = {Fusion Science and Technology},
   month = {3},
   pages = {1-13},
   publisher = {Taylor \& FrancisUS},
   title = {Real-Time Pellet Ablation Radiation Monitoring for Refined Plasma Core Density Control in ASDEX Upgrade},
   url = {https://www.tandfonline.com/doi/full/10.1080/15361055.2026.2629150},
   year = {2026}
}

@article{Maris2026,
   author = {A.D. Maris and C. Rea and A. Pau and J. Barr and K. Erickson and L. Schmitz and Z. Yan and R. Granetz and E. Marmar},
   doi = {10.1088/1741-4326/ae4efe},
   issn = {0029-5515},
   issue = {5},
   journal = {Nuclear Fusion},
   month = {5},
   pages = {056002},
   publisher = {IOP Publishing},
   title = {Real-time avoidance of the L-mode and H-mode density limit via machine-learned stability metrics},
   volume = {66},
   url = {https://iopscience.iop.org/article/10.1088/1741-4326/ae4efe},
   year = {2026}
}

@inproceedings{Herceg2013,
   author = {Martin Herceg and Michal Kvasnica and Colin N. Jones and Manfred Morari},
   doi = {10.23919/ECC.2013.6669862},
   isbn = {978-3-033-03962-9},
   booktitle = {2013 European Control Conference (ECC)},
   month = {7},
   pages = {502-510},
   publisher = {IEEE},
   title = {Multi-Parametric Toolbox 3.0},
   url = {https://ieeexplore.ieee.org/document/6669862/},
   year = {2013}
}

\end{document}